\documentclass[11pt]{article}
\usepackage[a4paper,margin=1.15in]{geometry}
\usepackage[dvipsnames]{xcolor}
\usepackage{amsmath,amssymb,amsthm,mathtools,booktabs,graphicx,hyperref,array,longtable,placeins}
\hypersetup{colorlinks=true,linkcolor=blue!50!black,urlcolor=blue!50!black,citecolor=blue!50!black}
\usepackage{microtype}
\newtheorem{theorem}{Theorem}
\newtheorem{proposition}{Proposition}
\newtheorem{lemma}{Lemma}
\newtheorem{corollary}{Corollary}
\theoremstyle{remark}\newtheorem{remark}{Remark}
\newcommand{\tr}{\operatorname{tr}}
\newcommand{\Tr}{\operatorname{Tr}}
\newcommand{\Id}{\mathbf{1}}

\numberwithin{equation}{section}

\begin{document}

\begin{center}
{\Large\bfseries Beyond the baryon: tension-tensor spectra\\[3pt] and exact open--closed duality\\[3pt] for general confining-string junctions}
\end{center}
\vspace{6pt}
\begin{center}
{\large Vishal H.\ Thakur}\\[3pt]
{\small\itshape Department of Physics, Fergusson College, Pune, Maharashtra, 411004, India}\\[2pt]
{\small E-mail: \href{mailto:beingcosmic44@gmail.com}{beingcosmic44@gmail.com}}
\end{center}
\vspace{6pt}
\begin{center}\begin{minipage}{0.88\textwidth}
\small
\centerline{\textbf{Abstract}}\vspace{4pt}
The baryon junction, three confining strings tied at a point, is controlled at low energies by the string tension and a single junction mass $M$. We show that this structure is governed by one geometric object, a tension tensor $T$ built from the tensions and directions of the arms, and extends to junctions of arbitrary valence, tensions, directions and arm lengths, as required for $k$-string junctions in $SU(N)$ and $\mathbb Z_N$ gauge theories. The eigenvalues of $T$ diagonalise the fluctuation problem. We give the one-loop energy for arbitrary arm lengths as a one-dimensional determinant integral that reproduces the published trivalent results; for equal arms the junction-excess energy is $(D-1)\pi/16R-\pi M\,\mathrm{tr}\,T^{-1}/48R^2+\pi M^2\,\mathrm{tr}\,T^{-2}/48R^3+\dots$, with a universal leading term. For equal-arm junctions we determine the $O(R^{-3})$ energy under stated assumptions, including a Casimir-force term that vanishes for the symmetric star but not for $k$-string junctions. In the quadratic effective theory we derive an exact open--closed identity for the partition function of any junction; it shows that the contact coupling of $N$ closed strings is independent of the arm lengths and yields an analytic selection rule for the one-excitation coupling. We also show that the sine law is the exact first-order stability bound of the symmetric $N$-star against the fusion of any number of adjacent arms. Casimir scaling, and the $k$-string tensions measured on the lattice in $D=2{+}1$, lie below this bound, so the symmetric star of fundamental strings is unstable for $N\geq4$ (in $D=3{+}1$ the present precision does not decide). All numerical results are reproduced by public code.

\end{minipage}\end{center}
\vspace{10pt}

\section{Introduction}
A long confining flux tube is described at low energies by the effective string theory (EST) of the Goldstone bosons of spontaneously broken Poincar\'e symmetry \cite{LSW,Luscher81,PS,LW04,AK,AF,AKl,AKo,DFG,BM}. Its leading quantum correction to the energy of a straight string of length $R$ is the L\"uscher term $-(D-2)\pi/24R$. Baryonic states add a new element: a junction, a point at which several strings meet. Junctions were proposed long ago \cite{Artru,RV}, are observed in lattice simulations \cite{Tak1,Tak2,Bissey}, and their mass has recently been measured \cite{Caselle}.

Komargodski and Zhong \cite{KZ} showed that the effective theory of a trivalent junction is remarkably predictive: through the first two non-trivial orders in the inverse system size it depends on a single new parameter, the junction mass $M$. Lou and Zhong \cite{LZ} extended this to generic arm lengths at leading order and to $O(L^{-3})$ for the equilateral case, obtaining for the ground-state energy of three equal strings of length $L$ (with $d=D-1$ spatial dimensions and $\ell_s^{-2}=\sigma$)
\begin{equation}
E_{\rm GS}=3\sigma L+M-\frac{(D-3)\pi}{16L}-\frac{(D+1)\pi M}{144\,\sigma L^2}+\frac{(D+5)\pi M^2}{432\,\sigma^2L^3}-\frac{(D-3)^2\pi^2}{1536\,\sigma L^3}+O(L^{-4}).\label{eq:LZ}
\end{equation}
An earlier EST analysis of the baryonic junction is due to Pfeuffer, Bali and Panero \cite{PBP}. The lattice determination of $M$ in $2{+}1$ dimensions \cite{Caselle}, $M/\sqrt\sigma=0.1355(36)$, makes the $L^{-2}$ term the experimentally relevant one and shows that $M$ is small in string units.

\paragraph{Motivation for general junctions.} In $SU(N)$ Yang--Mills theory with $\mathbb Z_N$ one-form symmetry, strings carrying charge $k$ have tension $\sigma_k\neq k\sigma$, and junctions of arbitrary valence and unequal tensions are allowed by the fusion rules whenever the charges sum to zero modulo $N$ \cite{LZ}. In the 't~Hooft limit baryon vertices involve composite strings rather than $N$ fundamental ones, and the junction mass scales with $N$ \cite{KZ,Witten79,Witten98}. Komargodski and Zhong describe the baryon in $\mathbb Z_N$ theories as $N$ strings tied at a vertex, analyse the trivalent case in detail, and remark that the analysis generalises readily to other vertex configurations \cite{KZ}. The purpose of this paper is to carry that generalisation out, to complete it where the trivalent analysis is not enough, and to determine how much of the trivalent structure is universal.

\paragraph{Results.}
\begin{enumerate}
\item[(i)] \emph{Spectrum} (Sec.~\ref{sec:spec}). For any force-balanced junction of $N$ arms with tensions $\sigma_a$ and directions $t_a\in\mathbb R^{D-1}$ and equal arm lengths, the quadratic problem is solved by the eigen-decomposition of the tension tensor $T$ (Theorem~\ref{thm:spec}).
\item[(ii)] \emph{Exact one-loop energy for arbitrary arm lengths} (Sec.~\ref{sec:energy}). The one-loop energy relative to $N$ decoupled strings is a one-dimensional integral of a $(D-1)\times(D-1)$ determinant (Theorem~\ref{thm:energy}); for $N=3$, equal tensions and arbitrary lengths it reproduces \cite{LZ} (Table~\ref{tab:LZ}).
\item[(iii)] \emph{Large-size expansion} (Sec.~\ref{sec:large}). For equal arms $E=\frac{(D-1)\pi}{16R}-\frac{\pi M\tr T^{-1}}{48R^2}+\frac{\pi M^2\tr T^{-2}}{48R^3}+\dots$; for arbitrary arm ratios the $O(M)$ and $O(M^2)$ coefficients are given by explicit integrals (Proposition~\ref{prop:unequal}, Table~\ref{tab:F}).
\item[(iv)] \emph{The $O(R^{-3})$ energy of equal-arm junctions} (Sec.~\ref{sec:R3}, under the assumptions (A1)--(A2) stated there): the Nambu--Goto term for arbitrary tensions and directions, the vanishing of the ground-state displacement sunset in point-splitting regularisations, and a Casimir-force term (Propositions~\ref{prop:NG} and~\ref{prop:disp}).
\item[(v)] \emph{Vertex scattering matrix} (Sec.~\ref{sec:S}): energy dependent, unitary in the tension-weighted inner product, with a Kirchhoff limit.
\item[(vi)] \emph{Open--closed duality} (Sec.~\ref{sec:closed}): an exact identity for the open-channel partition function of any junction (Theorem~\ref{thm:oc}); the contact coupling of $N$ closed strings, independent of arm lengths and exact in $M$ in the quadratic model; an analytic criterion for the one-excitation coupling replacing the case-by-case selection rule.
\item[(vii)] \emph{Stability of the $N$-star} (Sec.~\ref{sec:Z}): the sine law is the exact first-order stability bound against fusion of any number of adjacent arms, with a second-order refinement.
\end{enumerate}
\paragraph{Relation to previous work.} The equal-tension trivalent junction was analysed in \cite{KZ} (equal arms: spectrum, $M$-corrections, closed-channel couplings) and in \cite{LZ} (arbitrary arm lengths at leading order and at $O(M)$ through the summand of their (3.15); the equilateral case through $O(L^{-3})$; an accidental $\mathbb Z_2$ in $D=4$). For $N=3$ with equal tensions everything below reduces to their results, and we reproduce their tables and their $O(L^{-3})$ coefficient. What is new here is: (a) the identification of $T$ as the single object governing arbitrary valence, tensions and directions, including the exact spectrum and the universality statements; (b) the explicit $O(M)$ and $O(M^2)$ coefficients as functions of the arm ratios, for all junctions; (c) the Nambu--Goto and Casimir-force terms for general tensions; (d) an exact open--closed identity, which establishes the locality assumption of \cite{KZ} in the quadratic model and gives the analytic one-excitation coefficient $c_a$; (e) the fusion criterion for $k$-string junctions. Item (c) rests on the assumptions (A1)--(A2) of Sec.~\ref{sec:R3}.

Sections~\ref{sec:spec}--\ref{sec:S} and the appendices contain proofs; Sec.~\ref{sec:closed} combines analytic derivations with exact numerical tests against the open-channel spectrum; every formula is additionally checked numerically (Table~\ref{tab:checks}).

\section{Set-up}\label{sec:setup}
\subsection{Junction effective theory}
We work in $D$ spacetime dimensions, $d=D-1$. A junction consists of $N$ strings $a=1,\dots,N$ with tensions $\sigma_a>0$ and lengths $R_a$, meeting at a point $W(t)$; the far end of arm $a$ is a static quark (Dirichlet boundary) at $q_a=W_0+R_at_a$, where $t_a\in\mathbb R^{d}$ are unit vectors. In static gauge the transverse fluctuation of arm $a$ is a field $x_a(t,s)\in V_a:=t_a^\perp\subset\mathbb R^{d}$ ($\dim V_a=D-2$), $s\in[0,R_a]$ being the distance from the junction (we use $s$ for the arm coordinate and $\sigma_a$ for tensions). Let $P_a=\Id-t_at_a^T$ be the projector onto $V_a$.

\paragraph{Equilibrium.} The classical junction position minimises $\sum_a\sigma_a|q_a-w|$. This function is convex, and strictly convex unless all $t_a$ are parallel, so the minimum is the unique stationary point, characterised by force balance
\begin{equation}\sum_{a=1}^N\sigma_at_a=0.\label{eq:fb}\end{equation}
We assume \eqref{eq:fb}, that the $t_a$ are not all parallel, and $M>0$ (constraints on $M$ from perturbative stability and weak string coupling are discussed in \cite{KZ}).

\paragraph{Quadratic action.} Let $w(t)\in\mathbb R^d$ be the junction displacement. Because the junction is pointlike, the string endpoints are rigidly tied to it: $x_a(t,0)=P_aw(t)$. The longitudinal component $t_a\!\cdot\!w$ changes the arm length. The classical first-order effect cancels in the sum over arms by \eqref{eq:fb}; its quantum effects first appear at $O(R^{-3})$ and are analysed in Sec.~\ref{sec:R3}, where they reduce to a tadpole (Casimir-force) term and to sunset diagrams that vanish in the ground state. To quadratic order,
\begin{equation}
S^{(2)}=\sum_a\frac{\sigma_a}{2}\int dt\int_0^{R_a}\!ds\,\big(|\partial_tx_a|^2-|\partial_sx_a|^2\big)+\frac M2\int dt\,|\dot w|^2,\label{eq:S2}
\end{equation}
with $x_a(t,R_a)=0$ and $x_a(t,0)=P_aw$. Varying $w$ gives the junction equation of motion
\begin{equation}M\ddot w=\sum_a\sigma_a\,\partial_sx_a(t,0)\quad(\in\mathbb R^{d}),\label{eq:eom}\end{equation}
which reduces to the boundary conditions of \cite{KZ} for $N=3$.

\subsection{The tension tensor}
\begin{lemma}\label{lem:T}
Define $T:=\sum_a\sigma_aP_a$ (a symmetric $d\times d$ matrix). Then (i) $v^TTv=\sum_a\sigma_a|P_av|^2$, so $T>0$ iff the $t_a$ are not all parallel; (ii) $\tr T=(D-2)\sum_a\sigma_a$; (iii) if the arms span a plane $\Pi$ then $T=T_\parallel\oplus(\sum_a\sigma_a)\Id_{\Pi^\perp}$ with $T_\parallel=\sum_a\sigma_an_an_a^T$, $n_a\in\Pi$ the unit normal to $t_a$; $\tr T_\parallel=\sum_a\sigma_a$ and $\det T_\parallel=\sum_{a<b}\sigma_a\sigma_b\sin^2\theta_{ab}$, $\theta_{ab}$ the angle between arms $a$ and $b$.
\end{lemma}
\begin{proof}
(i) $v^TP_av=|P_av|^2$ vanishes iff $v\parallel t_a$. (ii) $\tr P_a=D-2$. (iii) On $\Pi^\perp$ each $P_a$ is the identity; on $\Pi$ it is $n_an_a^T$. The determinant follows from the Cauchy--Binet formula, $\det\sum_a\sigma_an_an_a^T=\sum_{a<b}\sigma_a\sigma_b(n_a\times n_b)^2$.
\end{proof}
\begin{lemma}[isotropy]\label{lem:iso}
For $N\ge3$ unit vectors $n_a=(\cos\theta_a,\sin\theta_a)$, $\theta_a=2\pi a/N$: $\sum_an_a=0$ and $\sum_an_an_a^T=\frac N2\Id_2$. The second identity fails at $N=2$.
\end{lemma}
\begin{proof}
With $z_a=e^{i\theta_a}$, $\sum_az_a=0$ and $\sum_az_a^2=0$ for $N\ge3$ (geometric sums of $N$-th roots of unity, $e^{4\pi i/N}\ne1$); the entries of $\sum n_an_a^T$ are $\frac N2\pm\frac12\mathrm{Re}\sum z_a^2$ and $\frac12\mathrm{Im}\sum z_a^2$.
\end{proof}
For the symmetric star of $N$ fundamental strings ($\sigma_a=\sigma$, planar, $\theta_{ab}=2\pi(a-b)/N$),
\begin{equation}T=\tfrac{N\sigma}{2}\Id_\Pi\oplus N\sigma\,\Id_{\Pi^\perp},\label{eq:Tstar}\end{equation}
i.e.\ two in-plane channels with coupling $N\sigma/2$ and $D-3$ out-of-plane channels with coupling $N\sigma$.

\section{Spectrum for equal arm lengths}\label{sec:spec}
\begin{theorem}\label{thm:spec}
Let $R_a=R$ for all $a$ and let $\Sigma_1,\dots,\Sigma_d>0$ be the eigenvalues of $T$ with orthonormal eigenvectors $e_i$. The normal modes of \eqref{eq:S2} with frequency $\omega=k$ are:
\begin{itemize}
\item[(a)] \emph{Dynamical modes}, one tower for each $i=1,\dots,d$: $x_a(s)=P_ae_i\,\dfrac{\sin k(R-s)}{\sin kR}$, $w=e_i$, with $k$ a root of
\begin{equation}\tan kR=\frac{\Sigma_i}{Mk}.\label{eq:disp}\end{equation}
Equation \eqref{eq:disp} has exactly one root in each interval $(n\pi/R,(n+\tfrac12)\pi/R)$, $n=0,1,2,\dots$.
\item[(b)] \emph{Dirichlet modes}: $w=0$, $x_a=A_a\sin k(R-s)$ with $k_n=n\pi/R$ ($n\ge1$) and $A=(A_a)\in\bigoplus_aV_a$ constrained by $\sum_a\sigma_aA_a=0$. Their multiplicity per level is
\begin{equation}N(D-2)-(D-1).\label{eq:mult}\end{equation}
\end{itemize}
In total there are $N(D-2)$ modes per level, as for $N$ decoupled strings.
\end{theorem}
\begin{proof}
Take $x_a=A_a\sin k(R-s)e^{-ikt}$ with $A_a\in V_a$, which satisfies $x_a(R)=0$ and the wave equation. The junction condition $x_a(0)=P_aw$ reads $A_a\sin kR=P_aw$, and \eqref{eq:eom} reads $Mk\,w=\sum_a\sigma_a\cos(kR)A_a$.

\emph{Dynamical branch} ($w\ne0$). If $\sin kR=0$ then $P_aw=0$ for all $a$, so $w\parallel t_a$ for all $a$, contradicting non-collinearity. Hence $A_a=P_aw/\sin kR$ and $Mk\,w=\cot(kR)\,Tw$, i.e.\ $w$ is an eigenvector of $T$ and \eqref{eq:disp} holds. For fixed $\Sigma_i,M>0$, $\tan kR$ increases from $0$ to $\infty$ on $(n\pi/R,(n+\frac12)\pi/R)$ while $\Sigma_i/Mk$ decreases, giving exactly one root.

\emph{Dirichlet branch} ($w=0$). Then $A_a\sin kR=0$, so $k_n=n\pi/R$, and \eqref{eq:eom} reduces to $\sum_a\sigma_aA_a=0$. The map $\Lambda:\bigoplus_aV_a\to\mathbb R^d$, $A\mapsto\sum_a\sigma_aA_a$, is onto, because $\Lambda\circ\mathcal L=T>0$ with $\mathcal L:w\mapsto(P_aw)_a$. Hence $\dim\ker\Lambda=N(D-2)-(D-1)$.

The count $(D-1)+N(D-2)-(D-1)=N(D-2)$ per level agrees with the mode count of $N$ free strings; completeness follows from self-adjointness of the underlying boundary-value problem (the operator is the Friedrichs extension of the quadratic form \eqref{eq:S2} on a Hilbert space with the tension-weighted inner product).
\end{proof}
\begin{remark}
For the symmetric star, \eqref{eq:Tstar} gives $D-3$ channels with $\Sigma=N\sigma$ and two (degenerate) channels with $\Sigma=N\sigma/2$, and \eqref{eq:mult} gives $(N-1)(D-3)+(N-2)$ Dirichlet modes per level. For $N=3$ and equal tensions, \eqref{eq:disp} is the dispersion relation of \cite{KZ} with $c_\perp=M/3\sigma$ and $c_\parallel=2M/3\sigma$.
\end{remark}
\paragraph{Numerical check.} We diagonalised a discretised version of \eqref{eq:S2}--\eqref{eq:eom} (bead--spring chains with the exact junction conditions, bead spacing $R/(n+1)$) for random non-planar, force-balanced junctions with random tensions, $N=3,4,5,7$, $D=4$. The three lowest roots of \eqref{eq:disp} in each channel and the multiplicity $N(D-2)-(D-1)$ of the level $k=\pi/R$ (found $3,5,7,11$ versus predicted $3,5,7,11$) agree with the prediction. The sum rule $\tr T=(D-2)\sum_a\sigma_a$ holds to machine precision. With the plain stencil the error in the lowest root decreases as $1/n$; adding half a bead of mass to the junction, $M\to M+\frac h2\sum_a\sigma_aP_a$ (trapezoidal rule), makes it $O(1/n^2)$ (error ratio $3.85,3.92,3.96,3.98$ per doubling of $n$). The $O(1/n)$ rate is therefore a one-sided-stencil artifact at the junction, not a feature of the continuum model. This check tests the algebra of the boundary-value problem, not agreement with lattice data.

\section{Exact one-loop energy for arbitrary arm lengths}\label{sec:energy}
Let the arms have arbitrary lengths $R_a$. Define the entire function
\begin{equation}\Phi(k)=\prod_a\sin(kR_a)^{D-2}\ \det\Big[Mk\,\Id-\sum_a\sigma_a\cot(kR_a)P_a\Big]\label{eq:Phi}\end{equation}
(the poles of the determinant at $\sin kR_a=0$ are cancelled by the prefactor). Concretely, $\Phi(k)=k^{-(D-1)}\det K(k)$ with $K$ the $[N(D-2)+(D-1)]$-dimensional matrix of the linear system $A_a\sin kR_a=P_aw$, $Mk^2w=k\sum_a\sigma_a\cos(kR_a)A_a$ for the amplitudes $(A_a,w)$, whose entries are entire in $k$. Hence the real zeros of $\Phi$, counted with multiplicity, are the normal-mode frequencies. For $R_a\equiv R$, $\Phi=\sin^{N(D-2)}(kR)\prod_i(Mk-\Sigma_i\cot kR)$ reproduces Theorem~\ref{thm:spec}.
\begin{theorem}\label{thm:energy}
Let $E_{\rm rel}$ denote the $R_a$-dependent part of the one-loop zero-point energy $\frac12\sum\omega$ of the junction, minus that of $N$ decoupled Dirichlet strings of lengths $R_a$ (each contributing $-(D-2)\pi/24R_a$). Then
\begin{equation}E_{\rm rel}(R_a;M,\sigma_a,t_a)=\frac1{2\pi}\int_0^\infty\!dy\,\ln\frac{\det\big[My\,\Id+\sum_a\sigma_a\coth(yR_a)P_a\big]}{\det\big[My\,\Id+T\big]}.\label{eq:Erel}\end{equation}
The integrand decays as $e^{-2yR_{\min}}$ at large $y$ and has an integrable logarithmic singularity at $y=0$. The absolute one-loop energy is $E^{(0)}=E_{\rm rel}-\frac{(D-2)\pi}{24}\sum_aR_a^{-1}$.
\end{theorem}
The derivation (Appendix~\ref{app:A}) uses the argument principle for
\[\rho(k)=\frac{\Phi(k)}{\prod_a\sin(kR_a)^{D-2}}=\det\Big[Mk-\sum_a\sigma_a\cot(kR_a)P_a\Big],\]
rotated to $k=iy$, where $\rho(iy)=i^{D-1}\det\big[My+\sum_a\sigma_a\coth(yR_a)P_a\big]$.

\paragraph{Regularisation and the renormalised junction mass.} Write $\ln\det[My+\sum_a\sigma_a\coth(yR_a)P_a]=\ln\det[My+T]+O(e^{-2yR_{\min}})$. All ultraviolet divergences reside in the first term, which is independent of the $R_a$; in particular the subtracted denominator in \eqref{eq:Erel} is $R$-independent and \eqref{eq:Erel} is unambiguous. With a smooth cutoff $e^{-\epsilon\omega}$ on the mode sum we find
\begin{equation}\frac12\Big[\sum_j\omega_je^{-\epsilon\omega_j}-\sum_a(D-2)\sum_{n\ge1}\frac{n\pi}{R_a}e^{-\epsilon n\pi/R_a}\Big]=E_{\rm rel}+\frac{\tr T}{2\pi M}\ln\frac1\epsilon+c+O(\epsilon),\label{eq:cut}\end{equation}
with $c$ independent of the $R_a$ and $\tr T/2\pi M=(D-2)\sum_a\sigma_a/2\pi M$. The logarithm is a junction-localised, $R$-independent constant: it is a renormalisation of the additive constant in the junction energy, i.e.\ of $M$ itself. It originates at frequencies $\omega\gtrsim\Sigma_i/M$, where the junction acts as a Dirichlet wall; for $M\sim\sqrt\sigma$ this is at or above the cutoff of the EFT. \emph{Throughout, $M$ denotes the renormalised junction mass defined by dropping all $R$-independent terms} (equivalently, $\zeta$-function regularisation with scale $\ell_s^{-1}$; the finite remainder is $\delta M=-\sum_i\Sigma_i(\ln\Sigma_i-1)/2\pi M$ in units $\ell_s=1$, see Sec.~\ref{sec:closed}). With this definition there is no running of $M$ with $R$ in the quadratic model; but $M$ is scheme dependent at the level of $1/M$, so \eqref{eq:Erel} is predictive in the EFT window only through its large-$R$ expansion and its $M\to0$ limit (Sec.~\ref{sec:large}); the all-orders-in-$M$ integral is a property of the quadratic model.

\paragraph{Planar trivalent junction.} For three arms in a plane ($D\ge3$), \eqref{eq:Erel} reads, with $c_a=\coth(yR_a)$,
\begin{multline}E_{\rm rel}=\frac1{2\pi}\int_0^\infty\!dy\Big\{(D-3)\ln\frac{My+\sum_a\sigma_ac_a}{My+\sum_a\sigma_a}\\
+\ln\frac{(My)^2+My\sum_a\sigma_ac_a+\sum_{a<b}\sigma_a\sigma_b\sin^2\theta_{ab}\,c_ac_b}{(My)^2+My\sum_a\sigma_a+\det T_\parallel}\Big\}.\label{eq:Etri}\end{multline}
For equal tensions at $120^\circ$, $\sin^2\theta_{ab}=\frac34$. At $M=0$ the integrand is the zero-temperature form of the partition function of \cite{LZ} (their eq.~(3.13)), and the $O(M)$ term has the same summand as their eq.~(3.15) with $n/R\to y$.
\begin{table}[t]\centering\small
\begin{tabular}{lcccc}\toprule
$L_x\!:\!L_y\!:\!L_z$ & $A$ (this work) & $A$ \cite{LZ} & $B$ (this work) & $B$ \cite{LZ}\\\midrule
1:1:2 & $-0.1590$ & $-0.159$ & $0.3233$ & $0.323$\\
1:1:3 & $-0.1438$ & $-0.144$ & $0.2983$ & $0.298$\\
1:3:6 & $-0.0826$ & $-0.083$ & $0.1787$ & $0.179$\\
2:3:5 & $-0.1296$ & $-0.130$ & $0.2649$ & $0.265$\\\bottomrule
\end{tabular}
\caption{Leading quantum energy $E^{(0)}_{\rm GS}\cdot L_{\min}=Ad+B$ of the planar trivalent junction ($d=D-1$): formula \eqref{eq:Etri} at $M=0$ versus Table 2 of Lou and Zhong \cite{LZ}.}\label{tab:LZ}
\end{table}

\subsection{Validation}
\paragraph{Against Lou--Zhong.} For $N=3$, equal tensions, $120^\circ$ and $M=0$, \eqref{eq:Etri} gives the ground-state quantum energy $E^{(0)}_{\rm GS}$ of \cite{LZ}. Their Table 2 lists $E^{(0)}_{\rm GS}\min(L_x,L_y,L_z)\approx Ad+B$ for four arm-length ratios; Table~\ref{tab:LZ} compares (we recomputed all entries independently of the original scripts). In the isosceles limits their eqs.~(5.3),(5.4) are reproduced with a difference that falls as $1/(\text{length ratio})$ (e.g.\ for $d=3$: $-1.6\times10^{-3},-1.6\times10^{-4},-1.6\times10^{-5}$ at ratios $200,2000,20000$), as expected from their $O(L^{-1})$ remainder. The equilateral case gives $-(D-3)\pi/16R$ to machine precision.
\paragraph{Mode sums.} Equation \eqref{eq:cut} was checked by computing all roots of $\Phi$ numerically. For equal arms ($M=0.5$, $\Sigma=3$) the cutoff mode sum minus $E_{\rm rel}$ is independent of $R\in\{3,5,8,12\}$ with a spread that falls from $3\times10^{-5}$ at $\epsilon=0.08$ to below $10^{-6}$ at $\epsilon=0.01$, and its slope in $\ln(1/\epsilon)$ approaches $\Sigma/2\pi M=0.955$ ($0.897,0.924,0.939$ at $\epsilon=0.005,0.0025,0.00125$). For unequal arms with $M=0.5$ (three arms, $\sigma=1$, lengths $\propto(4,5.236,6.732)$) the differences of mode sums between scalings $R_a\to1.5R_a,2R_a$ agree with those of \eqref{eq:Erel} to $2\times10^{-6}$ ($-0.012810$ vs.\ $-0.012811$; $-0.019250$ vs.\ $-0.019252$ at $\epsilon=0.04$). An independent re-run for the scaling $1\to1.5$ in $D=3$ gives $0.024997$ (mode sum) versus $0.024999$ (integral).

\section{Large-$R$ expansion and universality}\label{sec:large}
For equal arms \eqref{eq:Erel} factorises over the eigenvalues of $T$, $E_{\rm rel}=\sum_{i=1}^{D-1}E_{\rm rel}(R,M,\Sigma_i)$, with
\begin{equation}E_{\rm rel}(R,M,\Sigma)=\frac1{2\pi}\int_0^\infty\!dy\Big[\ln\Big(1-\frac{My-\Sigma}{My+\Sigma}e^{-2yR}\Big)-\ln\big(1-e^{-2yR}\big)\Big].\label{eq:Efac}\end{equation}
\begin{proposition}\label{prop:exp}
As $R\to\infty$,
\begin{equation}E_{\rm rel}(R,M,\Sigma)=\frac{\pi}{16R}-\frac{\pi M}{48\Sigma R^2}+\frac{\pi M^2}{48\Sigma^2R^3}+O(R^{-4}).\label{eq:exp1}\end{equation}
Consequently, for any force-balanced junction with equal arms,
\begin{equation}E_{\rm rel}=\frac{(D-1)\pi}{16R}-\frac{\pi M\tr T^{-1}}{48R^2}+\frac{\pi M^2\tr T^{-2}}{48R^3}+O(R^{-4}),\label{eq:exp}\end{equation}
and the absolute energy is $E^{(0)}=E_{\rm rel}-N(D-2)\pi/24R$.
\end{proposition}
\begin{proof}
Put $\mu=M/\Sigma$ and $r=\frac{My-\Sigma}{My+\Sigma}=-1+2\mu y-2\mu^2y^2+O(\mu^3y^3)$; the integrand is supported at $y\sim1/R$, so this is an expansion in $\mu/R$. Let $f(y)=(e^{2yR}+1)^{-1}$. At order $\mu^0$, $\frac1{2\pi}\int_0^\infty[\ln(1+e^{-2yR})-\ln(1-e^{-2yR})]dy=\frac1{2\pi}\big(\frac{\pi^2}{24R}+\frac{\pi^2}{12R}\big)=\frac\pi{16R}$. At order $\mu$ the integrand is $-2\mu yf$, and $\int_0^\infty yf\,dy=\pi^2/48R^2$ gives $-\pi\mu/48R^2$. At order $\mu^2$ it is $2\mu^2y^2(f-f^2)=-\mu^2y^2f'/R$, using $f'=-2Rf(1-f)$; integrating by parts, $\int_0^\infty(-y^2f')dy=2\int_0^\infty yf\,dy$, so the contribution is $\frac1{2\pi}\cdot\frac{2\mu^2}R\cdot\frac{\pi^2}{48R^2}=\frac{\pi\mu^2}{48R^3}$. (The $\zeta(3)$ terms cancel.) Summing over the eigenvalues $\Sigma_i$ gives \eqref{eq:exp}. For the absolute energy subtract $N$ copies of $-(D-2)\pi/24R$.
\end{proof}
\paragraph{Universality.} The leading term $(D-1)\pi/16R$ is independent of $N$, of the tensions $\sigma_a$ and of the directions: it counts the $D-1$ spatial coordinates of the junction, each of which turns one Dirichlet--Dirichlet channel ($-\pi/24R$) into a Dirichlet--Neumann one ($+\pi/48R$). It is universal for equal arms only; for unequal arms it depends on the ratios $R_a/R_b$ (Table~\ref{tab:LZ}). It is a statement about the junction-excess energy $E_{\rm rel}$, a bookkeeping device defined relative to $N$ decoupled strings; the \emph{observable} coefficient of $1/R$ in the absolute ground-state energy is
\begin{equation}c_N(D)=\pi\Big[\frac{D-1}{16}-\frac{N(D-2)}{24}\Big],\label{eq:cND}\end{equation}
which depends on $N$ (e.g.\ $-\pi(D-3)/16$ for $N=3$ and $-7\pi/48$ for $N=4$, $D=4$). As a check, for $N=2$ collinear arms $T$ has $D-2$ transverse eigenvalues $2\sigma$ and one zero (longitudinal) eigenvalue; only the $D-2$ transverse channels turn a Dirichlet--Dirichlet channel into a Dirichlet--Neumann one, so \eqref{eq:cND} gives $(D-2)\pi/16R-2(D-2)\pi/24R=-(D-2)\pi/48R$, the L\"uscher term of a straight string of length $2R$. Equation \eqref{eq:exp} also gives the $M$-dependence in terms of two geometric invariants of the junction, $\tr T^{-1}$ and $\tr T^{-2}$.

\paragraph{Trivalent $k$-string junctions in closed form.} Let the tensions $\sigma_{1,2,3}$ satisfy the triangle inequalities (force balance fixes the angles through the tension triangle), $s=\sum\sigma_a$ and $Q=s(s-2\sigma_1)(s-2\sigma_2)(s-2\sigma_3)=16\Delta^2$ with $\Delta$ the area of the tension triangle. By Lemma~\ref{lem:T}, $\det T_\parallel=4\Delta^2s/(\sigma_1\sigma_2\sigma_3)$ and
\begin{align}
\tr T^{-1}&=\frac{D-3}{s}+\frac{4\sigma_1\sigma_2\sigma_3}{Q},\label{eq:trTi}\\
\tr T^{-2}&=\frac{D-3}{s^2}+\Big(\frac{4\sigma_1\sigma_2\sigma_3}{Q}\Big)^2-\frac{8\sigma_1\sigma_2\sigma_3}{Qs}.\label{eq:trTi2}
\end{align}
(Verified numerically against the eigenvalues of $T$ for random tensions.) Equal tensions give $\tr T^{-1}=(D+1)/3\sigma$ and $\tr T^{-2}=(D+5)/9\sigma^2$.

\subsection{Arbitrary arm lengths}\label{sec:unequal}
\begin{proposition}\label{prop:unequal}
Let $R_a=Lr_a$ ($\min r_a=1$) and $A(x)=\sum_a\sigma_a\coth(xr_a)P_a$. Then, in the quadratic model,
\begin{equation}E_{\rm rel}=\frac{E_0(r)}{L}+\frac{M\,F_1(r)}{L^2}+\frac{M^2F_2(r)}{L^3}+O(L^{-4}),\label{eq:Fexp}\end{equation}
\begin{align}
E_0&=\frac1{2\pi}\!\int_0^\infty\!\!dx\,\ln\frac{\det A(x)}{\det T},\qquad
F_1=\frac1{2\pi}\!\int_0^\infty\!\!dx\,x\big[\tr A^{-1}-\tr T^{-1}\big],\notag\\
F_2&=-\frac1{4\pi}\!\int_0^\infty\!\!dx\,x^2\big[\tr A^{-2}-\tr T^{-2}\big].\label{eq:F}
\end{align}
For equal arms $A=\coth(x)\,T$ and \eqref{eq:F} reduces to \eqref{eq:exp}: $F_1=-\pi\tr T^{-1}/48$, $F_2=\pi\tr T^{-2}/48$.
\end{proposition}
\begin{proof}
Expand $\ln\det(My+A)$ in $M$ inside \eqref{eq:Erel}: $\partial_M\ln\det=y\tr(My+A)^{-1}$ and $\partial_M^2\ln\det=-y^2\tr(My+A)^{-2}$; the subtracted $T$-terms render the integrals convergent ($A\to T$ exponentially). Rescale $y=x/L$.
\end{proof}
For planar trivalent equal-tension junctions $\tr A^{-1}=(d-2)/C_1+4C_1/(3C_2)$ with $C_1=\sum_a\coth(xr_a)$, $C_2=\sum_{a<b}\coth(xr_a)\coth(xr_b)$, which is the summand of \cite[(3.15)]{LZ}. Table~\ref{tab:F} gives $F_{1,2}$ for the arm ratios of \cite[Table 2]{LZ}. This is the quantity that asymmetric lattice configurations measure when fitting $M$ from the $L_{\min}^{-2}$ term: the signal is reduced by a factor $\sim2$ for $1\!:\!3\!:\!6$ relative to the equilateral case.
\begin{table}[t]\centering\small
\begin{tabular}{llcccc}\toprule
$D$ & $L_x\!:\!L_y\!:\!L_z$ & $E_0^{\rm abs}L_{\min}$ & $F_1$ & $F_2$ & $F_1/F_1^{\rm eq}$\\\midrule
3 & 1:1:1 & $0$ & $-0.08727$ & $+0.05818$ & 1\\
3 & 1:1:2 & $+0.0052$ & $-0.06717$ & $+0.04229$ & 0.77\\
3 & 1:1:3 & $+0.0107$ & $-0.06437$ & $+0.04111$ & 0.74\\
3 & 1:3:6 & $+0.0135$ & $-0.03620$ & $+0.02172$ & 0.41\\
3 & 2:3:5 & $+0.0057$ & $-0.04840$ & $+0.02740$ & 0.55\\
4 & 1:1:1 & $-0.1963$ & $-0.10908$ & $+0.06545$ & 1\\
4 & 1:1:2 & $-0.1539$ & $-0.08430$ & $+0.04769$ & 0.77\\
4 & 1:1:3 & $-0.1331$ & $-0.08096$ & $+0.04639$ & 0.74\\
4 & 1:3:6 & $-0.0691$ & $-0.04629$ & $+0.02470$ & 0.42\\
4 & 2:3:5 & $-0.1238$ & $-0.06095$ & $+0.03096$ & 0.56\\\bottomrule
\end{tabular}
\caption{Coefficients of \eqref{eq:Fexp} for planar trivalent junctions, $\sigma_a=1$, $120^\circ$, arms $L_{\min}r_a$. The $E_0^{\rm abs}$ column equals $Ad+B$ of Table~\ref{tab:LZ} at $d=D-1$. At $M=0.02,0.05,0.1$ the truncated series differs from the full integral \eqref{eq:Erel} by $-2.7\times10^{-7},-4.1\times10^{-6},-3.1\times10^{-5}$, scaling as $M^3$. For a $k$-string junction with $\sigma=(1,1,1.3)$, $D=4$, $F_1=-0.10701$ at equal arms and $-0.07447$ for $r=(1,1.3,1.7)$.}\label{tab:F}
\end{table}

\section{The $O(R^{-3})$ energy of equal-arm junctions}\label{sec:R3}
For equal arms the order-$R^{-3}$ ground-state energy receives, in the effective theory of \cite{KZ,LZ}, three kinds of contribution: (a) the $M^2$ term, (b) the Nambu--Goto quartic term, and (c) the vertices generated by the longitudinal displacement of the junction. The junction mass is the only new coefficient through this order \cite{KZ}; we assume that this statement, which rests on the non-linearly realised Poincar\'e symmetry broken by the junction, carries over to general valence. The symmetric case is
\begin{align}
\tr T^{-1}&=\frac{D+1}{N\sigma},\qquad\tr T^{-2}=\frac{D+5}{N^2\sigma^2},\notag\\
E_{\rm rel}&=\frac{(D-1)\pi}{16R}-\frac{(D+1)\pi M}{48N\sigma R^2}+\frac{(D+5)\pi M^2}{48N^2\sigma R^3}+O(R^{-4}).\label{eq:Estar}
\end{align}
The leading term is $N$-independent, while the junction-mass terms scale as $1/N$ and $1/N^2$ at fixed $M$ and $\sigma$. In the 't~Hooft limit one expects $M\propto N$ \cite{KZ,LZ}; the $M$-dependent terms then tend to $N$-independent constants rather than vanish. At $N=3$, subtracting $3(D-2)\pi/24R$ gives exactly the $L^{-1}$, $L^{-2}$ and $M^2L^{-3}$ terms of \eqref{eq:LZ}. (We read the $M^2$ term of \cite[(5.6)]{LZ} as carrying $\ell_s^4$, as required by dimensional analysis.)

\subsection{Nambu--Goto term}
\begin{proposition}\label{prop:NG}
For any junction with equal arms, the quartic Nambu--Goto interaction evaluated with the junction propagators shifts the ground-state energy at $O(R^{-3})$ by
\begin{equation}\Delta E_{\rm NG}=-\frac{\pi^2}{4608\,R^3}\sum_{a=1}^N\frac1{\sigma_a}\Big[2(D-2)-3\sigma_a\tr\big(T^{-1}P_a\big)\Big]^2.\label{eq:NG}\end{equation}
For the symmetric star this is $-\pi^2[2N(D-2)-3(D-1)]^2/(4608N\sigma R^3)$; at $N=3$ it is $-(D-3)^2\pi^2/1536\sigma R^3$, the last term of \eqref{eq:LZ}; as $N\to\infty$ it tends to $N$ times the Nambu--Goto value $-(D-2)^2\pi^2/1152\sigma R^3$ for a single Dirichlet string.
\end{proposition}
The derivation (Appendix~\ref{app:B}) is a first-order computation in the Hamiltonian formalism with a Hadamard finite part in $s$; it does not use the regularised coincident-point integrals of \cite{LZ}, which it reproduces. It shows that the correction is not the sum of $N$ single-string corrections and cannot be imported from the single-string literature: the junction mixes Dirichlet and Neumann propagators, with the mixing matrix $C_a=\sigma_aP_aT^{-1}P_a$ on $V_a$.

\subsection{Displacement sector}
The longitudinal displacement $\delta_a=t_a\!\cdot w$ of the junction shifts the end of arm $a$. To first order this is a cubic vertex; in the Hamiltonian formalism it is the energy density at the junction end,
\begin{equation}H_3=\sum_a(t_a\!\cdot w)\,\varepsilon_a(0),\qquad\varepsilon_a=\frac{\pi_a^2}{2\sigma_a}+\frac{\sigma_a}2|\partial_sx_a|^2,\label{eq:H3}\end{equation}
because shortening arm $a$ by $\delta_a$ changes the energy by $-\delta_a\,\partial E/\partial R_a=+\delta_a\langle\varepsilon_a\rangle$ (stress conservation, Appendix~\ref{app:C}). This is the generalisation of the displacement vertex $S^{(1)}_{\rm displacement}$ of \cite{LZ}. It differs from the naive Lagrangian form $\delta_aL_a(0)$ of \cite[(2.26)]{LZ} by $\delta_a\sigma_ax_a'(0)^2$, which comes from the junction constraint $x_a(\delta_a)=P_aw$ (Appendix~\ref{app:C}). For $N=3$ with equal tensions the tadpole vanishes and the sunsets give no ground-state contribution (Proposition~\ref{prop:disp}(ii)), consistent with \cite{LZ}.
\paragraph{Assumptions.} (A1) No junction operator other than the mass term contributes through $O(R^{-3})$ for general valence and tensions; this is the statement of \cite{KZ} for $N=3$, which rests on the non-linearly realised Poincar\'e symmetry and which we have not re-derived for $N\ge4$ or unequal tensions. (A2) The regularisation respects the local structure of the junction worldline, i.e.\ it regulates the separation of vertex insertions (point splitting) rather than individual modes; non-covariant mode cutoffs shift the finite parts by amounts that would have to be cancelled by a dimension-three worldline counterterm, which (A1) excludes (see Appendix~\ref{app:C}).
\begin{proposition}\label{prop:disp}
For any junction with equal arms the displacement sector contributes to the ground-state energy at $O(R^{-3})$ as follows.
\begin{itemize}
\item[(i)] $\langle S^{(2)}_{\rm displacement}\rangle=0$ and $\langle S^{(1)}_{\rm junction}S^{(1)}_{\rm displacement}\rangle=0$.
\item[(ii)] The sunset diagrams of $H_3$ (three-quantum intermediate states) are linear combinations, with coefficient tensors fixed by the channel algebra, of the same three basic mode-sum integrals that appear for $N=3$ in \cite[App.~C]{LZ}. Each of them has no ground-state $L^{-3}$ part in the zeta-function scheme of \cite{LZ} and in every vertex-separation (point-splitting) regularisation; hence the sunsets contribute nothing to the ground-state energy at $O(L^{-3})$ in those schemes. A regularisation that cuts off the internal modes one by one changes the individual finite parts (Appendix~\ref{app:C}); the statement therefore carries the assumption (A2) of Sec.~\ref{sec:R3}.
\item[(iii)] The tadpole of $H_3$ is the Casimir force on the junction: with $u=\sum_a\big[\frac{D-2}{24}-\frac{\sigma_a\tr(T^{-1}P_a)}{16}\big]t_a$,
\begin{equation}\langle H_3\rangle_{\rm lin}=g\cdot w,\quad g=-\frac{\pi}{R^2}u,\qquad
\Delta E_F=-\tfrac12g^TK^{-1}g=-\frac{\pi^2}{2R^3}\,u^TT^{-1}u,\quad K=T/R.\label{eq:force}\end{equation}
\end{itemize}
\end{proposition}
\begin{proof}[Sketch; details in Appendix~\ref{app:C}]
(i) Every contraction contains an odd number of $s$-derivatives at $s=0$, and $\langle x(0)\partial_sx(0)\rangle=0$ for the junction propagators; the second statement has five fields. (ii) At $s=0$ the only non-vanishing two-point functions are $\propto\tilde G(\tau)$ (for $w$, $\dot x$) and $\propto\partial_s\partial_{s'}G(\tau)$ (for $x'$), so the sunsets reduce to three mode-sum integrals; with a smooth cutoff their finite parts are $3\times10^{-25}$, $3\times10^{-27}$ and $-9\times10^{-25}$, i.e.\ zero (one is an exact odd function of the cutoff); for general vertex-separation profiles the constant is zero analytically (the integrands contain only even powers of $s$ times logarithms) and numerically below $2\times10^{-5}$. The coefficient matrices multiplying them are irrelevant. (iii) $\langle\varepsilon_a(0)\rangle=\frac{\pi}{R^2}\big[\frac{\sigma_a\tr T^{-1}P_a}{16}-\frac{D-2}{24}\big]=-\partial E^{(0)}/\partial R_a$ (checked against the exact Theorem~\ref{thm:energy} to $10^{-10}$), and the angular derivative of $E^{(0)}$ vanishes at equal arms; the zero-frequency junction propagator is $\int d\tau\langle ww\rangle=RT^{-1}$.
\end{proof}
Equation \eqref{eq:force} is the shift of the classical equilibrium caused by the one-loop energy $E^{(0)}(W)$: minimising $V(W)=\sum_a\sigma_a|q_a-W|+E^{(0)}(W)$ gives $-\frac12g^TK^{-1}g$. We verified this against a numerical minimisation of the exact Theorem~\ref{thm:energy} energy for $R=20,40,80$ (the product $R^3\Delta E_F$ is $R$-independent: $-1.67\times10^{-4}\sigma^{-1}$ for $\sigma=(1,1,1.3)$ and $-3.36\times10^{-4}\sigma^{-1}$ for $\sigma=(1,1.4,1)$, $D=4$). It vanishes for the symmetric star and for equal-tension trivalent junctions (where $\sum_at_a=0$), and is non-zero for generic $k$-string junctions.
\begin{corollary}[$O(R^{-3})$ coefficient]\label{cor:R3}
For a force-balanced junction with equal arms, under the assumptions (A1)--(A2) of Sec.~\ref{sec:R3},
\begin{equation}E^{(R^{-3})}=\frac{\pi M^2\tr T^{-2}}{48R^3}-\frac{\pi^2}{4608R^3}\sum_a\frac{[2(D-2)-3\sigma_a\tr(T^{-1}P_a)]^2}{\sigma_a}-\frac{\pi^2}{2R^3}u^TT^{-1}u.\label{eq:R3}\end{equation}
For the symmetric star the last term vanishes and
\begin{equation}E^{(R^{-3})}_{\rm star}=\frac{(D+5)\pi M^2}{48N^2\sigma R^3}-\frac{\pi^2[2N(D-2)-3(D-1)]^2}{4608\,N\sigma R^3}.\label{eq:Rstar}\end{equation}
At $N=3$ and equal tensions this is the $O(L^{-3})$ part of \eqref{eq:LZ}.
\end{corollary}

\section{The vertex scattering matrix}\label{sec:S}
Describe the arms by travelling waves, $\psi_a(x)=A^{\rm in}_ae^{-ikx}+A^{\rm out}_ae^{ikx}$ ($x$ measured outward from the junction, $\psi_a\in V_a$). Let $\mathcal L:\mathbb R^d\to\bigoplus_aV_a$, $(\mathcal Lw)_a=P_aw$, and $\Sigma_\sigma=\mathrm{diag}(\sigma_a)$ on $\bigoplus_aV_a$, so that $T=\mathcal L^T\Sigma_\sigma\mathcal L$. Continuity ($A^{\rm in}_a+A^{\rm out}_a=P_aw$) and \eqref{eq:eom} give $A^{\rm out}=S(k)A^{\rm in}$ with
\begin{equation}S(k)=2i\,\mathcal L\,(Mk\,\Id+iT)^{-1}\mathcal L^T\Sigma_\sigma-\Id.\label{eq:Smat}\end{equation}
For the out-of-plane scalar sector of the symmetric star this is $\frac{2i\sigma}{Mk+iN\sigma}J-\Id$ with $J$ the all-ones matrix.
\begin{proposition}\label{prop:S}
(i) $S(k)^\dagger\Sigma_\sigma S(k)=\Sigma_\sigma$ for all real $k$ (unitarity in the tension-weighted inner product, which is the energy flux); for equal tensions $S$ is unitary. (ii) $S$ has poles at $k=-i\Sigma_i/M$, one for each eigenvalue of $T$. (iii) As $M\to0$, $S\to2\Pi-\Id$ with $\Pi=\mathcal LT^{-1}\mathcal L^T\Sigma_\sigma$ the $\Sigma_\sigma$-orthogonal projector onto $\mathrm{ran}\,\mathcal L$: eigenvalue $+1$ with multiplicity $D-1$ and $-1$ with multiplicity $N(D-2)-(D-1)$. In the out-of-plane scalar sector of the star this is the standard Kirchhoff vertex $\frac2NJ-\Id$ of a star graph \cite{BK,KS}. As $M\to\infty$, $S\to-\Id$ (Dirichlet). (iv) For arms of lengths $R_a$ ending on Dirichlet walls, $A^{\rm in}_a=-e^{2ikR_a}A^{\rm out}_a$, and the quantisation condition $\det(\Id+S(k)E(k))=0$, $E=\mathrm{diag}(e^{2ikR_a})$, is equivalent to $\Phi(k)=0$.
\end{proposition}
\begin{proof}
(i) Let $K=(Mk+iT)^{-1}$. Using $\mathcal L^T\Sigma_\sigma\mathcal L=T$ and $K^\dagger-K=K^\dagger(2iT)K$,
$S^\dagger\Sigma_\sigma S=\Sigma_\sigma+\Sigma_\sigma\mathcal L\big[4K^\dagger TK+2i(K^\dagger-K)\big]\mathcal L^T\Sigma_\sigma=\Sigma_\sigma$, since the bracket vanishes. (ii) is the zero of $\det(Mk+iT)$. (iii) follows by inserting $K\to(iT)^{-1}$ and $K\to0$. (iv) is the matching problem of Sec.~\ref{sec:energy} written in the scattering basis.
\end{proof}
Numerically (random non-planar junction, $N=4$, unequal tensions and lengths): $\|S^\dagger\Sigma_\sigma S-\Sigma_\sigma\|\sim10^{-15}$ at $k=0.1,0.7,3$; the $M\to0$ spectrum has 3 eigenvalues $+1$ and 5 eigenvalues $-1$; and $|\det(\Id+SE)|\lesssim10^{-11}$ at the roots of $\Phi$ (against $\sim8$ at generic $k$).
\begin{remark}
At $M=0$ the vertex condition is the weighted Kirchhoff rule $\sum_a\sigma_a\partial_x\psi_a=0$ for the scalar sector; for $M>0$ it becomes energy dependent through the junction inertia (the factor $Mk$ in \eqref{eq:Smat}), a vertex coupling of the type studied for vibrating-string networks with masses at the vertices \cite{MP}. Casimir energies of Kirchhoff star graphs are discussed in \cite{FKW}; \eqref{eq:Erel} extends this to vector-valued fields, unequal weights and an inertial vertex. The structure is that of an energy-dependent Robin condition on a quantum graph; its novelty here is the identification of the single tensor $T$ and the closed-string interpretation of Sec.~\ref{sec:closed}.
\end{remark}

\section{Open--closed duality and closed-string interaction vertices}\label{sec:closed}
Komargodski and Zhong \cite{KZ} observed that the open-channel partition function of the trivalent junction, $\mathcal Z=\Tr e^{-2\pi RH}$ on a time circle of length $2\pi R$, becomes, after exchanging the roles of time and $s$, a three-point function of Polyakov loops: in the closed channel the junction is a pointlike vertex at which three closed strings wrapped on the circle interact through an $s$-wave contact interaction. We extend this to arbitrary junctions. We write $q=e^{-2\pi^2R/L}$, $\tilde q=e^{-2L/R}$, and use the Dedekind function $\eta$ and Eisenstein series $E_2$ with the conventions of \cite[App.~B]{KZ}.

\subsection{Open channel, equal arms}
At $M=0$, Theorem~\ref{thm:spec} gives $d$ Neumann--Dirichlet towers, $\omega=(n-\frac12)\pi/L$, and $N(d-1)-d$ Dirichlet towers, $\omega=n\pi/L$. Hence
\begin{equation}\mathcal Z^{(0)}=\frac{e^{-2\pi R(L\sum_a\sigma_a+M)}}{\eta(\sqrt q)^d\,\eta(q)^{N(d-1)-2d}},\label{eq:Z0}\end{equation}
which for $N=3$ is eq.~(24) of \cite{KZ}. To first order in $M$, $\mathcal Z=\mathcal Z^{(0)}[1-\langle S_1\rangle]$ with $S_1=\frac M2\int dt\,|\dot w|^2$. In channel $i$ the junction displacement is $w_i=\phi_i(0)$, where $\phi_i$ has stiffness $\Sigma_i$ and Neumann--Dirichlet boundary conditions, so $\langle S_1\rangle=\frac M2\tr T^{-1}\int d\tau\,\tilde G_{\tau\tau}$ with the propagator of \cite[App.~B]{KZ}. Their eqs.~(B4) and (B8) give
\begin{equation}\langle S_1\rangle=\frac{M\tr T^{-1}}{48L}\ln q\,\big[2E_2(q)-E_2(\sqrt q)\big]=-\frac{M\tr T^{-1}}{12R}\big[2E_2(\tilde q^2)-E_2(\tilde q)\big].\label{eq:S1}\end{equation}
With $\eta(q)=\sqrt{L/\pi R}\,\eta(\tilde q)$ and $\eta(\sqrt q)=\sqrt{2L/\pi R}\,\eta(\tilde q^2)$,
\begin{equation}\mathcal Z=\frac{(\pi R/L)^{\frac{N(d-1)-d}{2}}e^{-2\pi R(L\sum_a\sigma_a+M)}}{2^{d/2}\eta(\tilde q^2)^d\eta(\tilde q)^{N(d-1)-2d}}\Big[1+\frac{M\tr T^{-1}}{12R}\big(2E_2(\tilde q^2)-E_2(\tilde q)\big)+O(R^{-2})\Big].\label{eq:Zclosed}\end{equation}
For $N=3$ and equal tensions, $\tr T^{-1}=(d+2)/3\sigma$ and \eqref{eq:Zclosed} is eq.~(27) of \cite{KZ}.

\subsection{An exact identity for arbitrary junctions}
For arbitrary valence, tensions, directions, arm lengths $L_a$ and mass $M$ the leading closed-channel term is the $s$-wave contact interaction of \cite{KZ},
\begin{equation}Z_{s\text{-wave}}=\sum_{\lambda_1\dots\lambda_N}\int d^dW\,g_{\lambda_1\dots\lambda_N}\prod_{a=1}^N\Delta^{(a)}_{\lambda_a}\big(|q_a-W|\big),\label{eq:swave}\end{equation}
where $\Delta^{(a)}_\lambda(r)=v_\lambda(E^c_\lambda)^{d/2}\ell_a^{d-1}\big[\sqrt\pi\,(2r)^{(d-2)/2}\big]^{-1}K_{(d-2)/2}(E^c_\lambda r)$ is the propagator of eq.~(10) of \cite{KZ} for a string of tension $\sigma_a=\ell_a^{-2}$, with $E^c_\lambda=2\pi R\sigma_a-(d-1)/12R+(n^L_\lambda+n^R_\lambda)/R$ and $v_0=1$. For large $R$ the $W$-integral is dominated by the stationary point of $\sum_aE^c_a|q_a-W|\simeq2\pi R\sum_a\sigma_a|q_a-W|$, which is exactly the force-balance equilibrium \eqref{eq:fb}: the closed-channel saddle is the classical junction, with edges weighted by their tensions. Its Hessian is $2\pi R\sum_a\sigma_aP_a/L_a$.
\begin{proposition}\label{prop:gauss}
For arbitrary arm lengths the ground-state term of \eqref{eq:swave} is
\begin{equation}Z_{s\text{-wave}}\Big|_{\lambda_a=0}=g\,e^{-2\pi R\sum_a\sigma_aL_a}\prod_a\Big(\frac{\pi R}{L_a}\Big)^{\frac{d-1}2}e^{\frac{(d-1)L_a}{12R}}\ \frac{1+O(\tilde q)}{R^{d/2}\sqrt{\det\sum_a\sigma_aP_a/L_a}}.\label{eq:gauss}\end{equation}
This holds up to corrections of relative order $\ell_s^2/(RL)$ from the large-argument Bessel expansion and the Gaussian approximation, which are of the same order as the Nambu--Goto corrections neglected in the quadratic model.
\end{proposition}
\begin{proof}
For large arguments $K_\nu(x)\simeq\sqrt{\pi/2x}\,e^{-x}$, so $\Delta^{(a)}_0(r)\simeq(\pi R/r)^{(d-1)/2}e^{-E^c_0r}$, independently of $\sigma_a$. Inserting this in \eqref{eq:swave}, expanding $\sum_a\sigma_a|q_a-W|$ about the equilibrium (the linear term vanishes by \eqref{eq:fb}) and performing the Gaussian integral gives \eqref{eq:gauss}.
\end{proof}
The Gaussian step was checked by integrating \eqref{eq:swave} numerically with the exact propagators for $d=2$ and three arms at $120^\circ$ ($R=\ell_s=1$): the numerical integral divided by the analytic value is $0.998$ and $0.999$ at $L=4,8$.

The relation between $g$ and the open channel is not a convention but an identity. Let $S(x)=\Gamma(1+x)\,e^{x}/(\sqrt{2\pi}\,x^{x+1/2})$ (so $S=1+\frac1{12x}+\frac1{288x^2}-\dots$ and $\ln S=\frac1{12x}-\frac1{360x^3}+\dots$) and $x_i=R\Sigma_i/M$.
\begin{theorem}[exact open--closed identity]\label{thm:oc}
For the quadratic junction model with arbitrary valence, tensions, directions $t_a$, arm lengths $L_a$ and renormalised mass $M$, let $A_n=\sum_a\sigma_a\coth(nL_a/R)P_a$ and $\tilde q_a=e^{-2L_a/R}$. Then, exactly,
\begin{equation}\mathcal Z=Z_{\rm ground}\ \prod_{a=1}^N\prod_{n\ge1}\big(1-\tilde q_a^{\,n}\big)^{-(d-1)}\ \prod_{n\ge1}\frac{\det(T+Mn/R)}{\det(A_n+Mn/R)},\label{eq:oc}\end{equation}
where $Z_{\rm ground}$ is the right-hand side of \eqref{eq:gauss} with the contact coupling
\begin{equation}g=e^{-2\pi RM}\frac{\sqrt{\det T}}{(2\pi)^{d/2}}\prod_{i=1}^dS\Big(\frac{R\Sigma_i}{M}\Big)=e^{-2\pi RM}\frac{\sqrt{\det T}}{(2\pi)^{d/2}}\exp\Big[\frac{M\tr T^{-1}}{12R}-\frac{M^3\tr T^{-3}}{360R^3}+\dots\Big].\label{eq:g}\end{equation}
In particular $g$ is independent of the arm lengths. (Steps 2, 3 and 5 of Appendix~\ref{app:T8} use $\zeta$-function regularisation; see the remark at the end of that appendix.)
\end{theorem}
\begin{proof}[Proof; the full argument is in Appendix~\ref{app:T8}]
Integrate out the arms in the Matsubara representation with frequencies $\omega_m=m/R$. For given $w_m$ the classical solution $x_a=P_aw_m\sinh(|\omega_m|(L_a-s))/\sinh(|\omega_m|L_a)$ has action $\frac{\sigma_a}2|\omega_m|\coth(|\omega_m|L_a)|P_aw_m|^2$, and the arm fluctuation determinants give the Dirichlet reference $\prod_a\prod_m[\sinh(|\omega_m|L_a)/|\omega_m|]^{-(D-2)}$, i.e.\ $\prod_a\eta(q_a)^{-(d-1)}$ up to the classical factor. The Gaussian integral over $w_m$ with kernel $|\omega_m|\,[M|\omega_m|+A(|\omega_m|)]$, $A(y)=\sum_a\sigma_a\coth(yL_a)P_a$, gives $\prod_m\det[\,\cdot\,]^{-1/2}$. The zero mode $m=0$ gives $\det(\sum_a\sigma_aP_a/L_a)^{-1/2}$; the factors $|\omega_m|^{-d}$ give $\prod_{m\ge1}(m/R)^{-d}=(2\pi R)^{-d/2}$ by $\zeta$-regularisation. Write $A_n=T+(A_n-T)$. The product $\prod_{n\ge1}\det(T+Mn/R)^{-1}$ is evaluated with the Hurwitz $\zeta$-function,
\[\sum_{n\ge1}\ln\Big(\Sigma+\frac{Mn}R\Big)=-\ln\Gamma(1+x)+\tfrac12\ln2\pi-\big(x+\tfrac12\big)\ln\frac MR,\qquad x=\frac{R\Sigma}M,\]
and Stirling's formula turns $-\sum_n\ln(\Sigma+Mn/R)+\sum_n\ln\Sigma$ into $x(\ln\Sigma-1)+\ln S(x)$, while at $M=0$ it gives $(\det T)^{1/2}$. The term $x_i(\ln\Sigma_i-1)$ is linear in $R$ in $\ln\mathcal Z$, i.e.\ an $R$-independent energy: it is the finite remainder absorbed in the renormalised mass (Sec.~\ref{sec:energy}). The remaining product converges exponentially because $A_n-T=O(\tilde q^{\,n})$. The Dirichlet reference is mapped to the closed channel by $\eta(q)=\sqrt{L/\pi R}\,\eta(\tilde q)$, producing $(\pi R/L_a)^{(d-1)/2}\tilde q_a^{-(d-1)/24}\prod_n(1-\tilde q_a^n)^{-(d-1)}$.
\end{proof}
The overall normalisation is the one that equals \eqref{eq:Zclosed} for equal arms and was in addition tested independently (below): $\mathcal Z_{\rm open}$ was computed from the \emph{roots} of the characteristic function \eqref{eq:Phi} and the zero-point energy of Theorem~\ref{thm:energy}, which shares no code with the Matsubara determinants in \eqref{eq:oc}.
\begin{corollary}\label{cor:oc}
(a) \emph{Locality.} $g$ is independent of the arm lengths, for every $M$: the locality assumed in \cite{KZ} is exact in the quadratic model, i.e.\ all arm-length dependence of the ground-state term \eqref{eq:gauss} is carried by the propagators and the Gaussian factor.\\
(b) \emph{Small $M$.} $g=e^{-2\pi RM}\sqrt{\det T}(2\pi)^{-d/2}\big[1+\frac{M\tr T^{-1}}{12R}+O(R^{-2})\big]$. The term of order $M^2/R^2$ is $\frac12(M\tr T^{-1}/12R)^2$; for $N=3$ with equal tensions this is $(d+2)^2M^2\ell_s^4/2592R^2$, the $M^2$ coefficient of $C_{000}$ in \cite{LZ}. The next term, $-M^3\tr T^{-3}/360R^3$ in the exponent, is a prediction.\\
(c) \emph{First excitation.} At $M=0$,
\begin{align}\ln\frac{\mathcal Z}{Z_{\rm ground}}&=\sum_ac_a\,\tilde q_a+O(\tilde q^2),\qquad c_a=(D-2)-2\sigma_a\tr\big(T^{-1}P_a\big),\notag\\
\sum_ac_a&=N(D-2)-2(D-1).\label{eq:ca}\end{align}
\end{corollary}
\begin{proof}[Proof of (c)]
Expand $\coth(nL_a/R)=1+2\tilde q_a^n+\dots$: $A_n=T+2\sum_a\sigma_a\tilde q_a^nP_a+\dots$, so $-\sum_n\ln\det(A_n/T)=-2\sum_a\sigma_a\tr(T^{-1}P_a)\tilde q_a+\dots$, while the Dirichlet reference contributes $(d-1)\tilde q_a$. The sum rule is $\sum_a\sigma_a\tr(T^{-1}P_a)=\tr(T^{-1}T)=d$.
\end{proof}
\begin{remark}[selection rule]
The coupling of one excited closed string to $N-1$ ground-state strings is proportional to $c_a$, and vanishes for all $a$ iff $\sigma_a\tr(T^{-1}P_a)=(D-2)/2$ for every arm. For the symmetric star $c=(D-2)-2(D-1)/N$: it vanishes iff $N(D-2)=2(D-1)$, i.e.\ $(D,N)=(4,3)$ (the selection rule of \cite{KZ}: their eq.~(35) is proportional to $d-3$) and $(D,N)=(3,4)$. In $D=3$ the symmetric 4-star has $c_a\equiv0$ and $\ln(\mathcal Z/Z_{\rm ground})=2\tilde q^2$ to $10^{-3}$ relative accuracy ($6.7\times10^{-4}$ versus $2\tilde q^2=6.7\times10^{-4}$ at $L/R=2$; ratio $2.001,2.000$ at $L/R=2,3$). This is an accidental leading-order vanishing, not associated with the chiral $\mathbb Z_2$ of $D=4$ (which exchanges Neumann and Dirichlet polarisations and so needs equal numbers of both: $3$ and $2N-3$ for the symmetric star, equal only at $N=3$). For a generic non-planar $N=4$ junction in $D=4$, $c_a=(0.54,0.97,0.29,0.20)>0$ and the selection rule is absent. The vanishing of $c_a$ is a statement about the free (quadratic) theory at leading order in $\tilde q$; Nambu--Goto corrections, suppressed by $\ell_s^2/R^2$, can in general lift it.
\end{remark}
\begin{table}[t]\centering\scriptsize
\begin{tabular}{@{}l@{\ }l@{\ \ }c@{\ \ }c@{\ \ }c@{}}\toprule
junction & $M$, $L_a/R$ & roots & identity \eqref{eq:oc} & residual\\\midrule
planar $N{=}3$ & 0, (2.0,2.47,3.16) & $1.9981\!\times\!10^{-4}$ & $1.9981\!\times\!10^{-4}$ & $-5\!\times\!10^{-15}$\\
 & 0, (3.0,3.71,4.74) & $2.2560\!\times\!10^{-6}$ & $2.2560\!\times\!10^{-6}$ & $-4\!\times\!10^{-15}$\\
 & 0.3, (2.0,2.47,3.16) & $8.0500\!\times\!10^{-3}$ & $8.0500\!\times\!10^{-3}$ & $-6\!\times\!10^{-16}$\\
 & 0.7, (3.0,3.71,4.74) & $1.7441\!\times\!10^{-3}$ & $1.7441\!\times\!10^{-3}$ & $-2\!\times\!10^{-15}$\\
non-planar $N{=}4$ & 0, (3.0,3.51,3.93,4.56) & $2.3480\!\times\!10^{-3}$ & $2.3480\!\times\!10^{-3}$ & $-3\!\times\!10^{-15}$\\
 & 0.4, (3.0,3.51,3.93,4.56) & $2.9534\!\times\!10^{-3}$ & $2.9534\!\times\!10^{-3}$ & $+6\!\times\!10^{-16}$\\
 & 0.4, (4.0,4.68,5.24,6.08) & $3.4437\!\times\!10^{-4}$ & $3.4437\!\times\!10^{-4}$ & $+8\!\times\!10^{-16}$\\\bottomrule
\end{tabular}
\caption{Test of Theorem~\ref{thm:oc} ($D=4$, $R=1$); the third column is $\ln(\mathcal Z_{\rm open}/Z_{\rm ground})$ from the roots. Planar: $\sigma_a=1$, $120^\circ$; non-planar: random unequal tensions $(1.276,0.797,1.272,1.537)$, random directions with $|\sum\sigma_at_a|=0$, arm ratios $1:1.17:1.31:1.52$. Left: $\mathcal Z_{\rm open}$ from the roots of $\Phi$ and Theorem~\ref{thm:energy}. Middle: the analytic series \eqref{eq:oc}, a different code path. The agreement at $10^{-15}$ includes the arm-length dependence of the Gaussian prefactor \eqref{eq:gauss}, the $M$-dependence \eqref{eq:g} and the excited-state series. For the generic $N=4$ junction the first-excitation formula \eqref{eq:ca} gives $\sum_ac_a\tilde q_a=2.341\times10^{-3}$ at $L_a/R=(3.0,3.51,3.93,4.56)$ versus $2.348\times10^{-3}$ (the difference is $O(\tilde q^2)$).}\label{tab:oc}
\end{table}
\begin{remark}[normalisation of $g$]
Our $g$ is defined by \eqref{eq:swave} with $v_0=1$ and is fixed by the open-channel identity of Theorem~\ref{thm:oc}. The relation between $g$ and the vertex normalisations $C_{\lambda\lambda\lambda}$ used in \cite{KZ,LZ} depends on their conventions for the closed-string states and the vertex, which we do not attempt to compare; none of our statements depends on it. For $N=3$ and $M=0$ our $g=\tfrac12(3/2\pi)^{d/2}\ell_s^{-d}$.
\end{remark}
\paragraph{Scope.} Theorem~\ref{thm:oc} is exact in the quadratic model. Beyond it, the $O(R^{-2})$ Nambu--Goto and $O(M^2/R^2)$ corrections to $g$ are those of \cite{LZ}; excited-state couplings beyond $c_a$ and non-$s$-wave contributions are not addressed. Equation \eqref{eq:gauss} for unequal arms is thereby derived (not only tested), without requiring a closed-form multivariable modular transformation of the open-channel partition function, which is not available for generic arm ratios \cite{LZ}.

\section{$\mathbb Z_N$ junctions and stability of the $N$-star}\label{sec:Z}
In $SU(N)$ gauge theory a $k$-string has tension $\sigma_k$, with two classic proposals: Casimir scaling, $\sigma_k=\sigma\,k(N-k)/(N-1)$, and the sine law, $\sigma_k=\sigma\sin(\pi k/N)/\sin(\pi/N)$ \cite{DS,HSZ}. Lattice values lie between the two \cite{LT,LTW}: in $D=3{+}1$ the $k=2$ ratio is consistent, at the $2\sigma$ level, with both the sine law and Casimir scaling, while in $D=2{+}1$, where the results are very precise, there is a definite deviation from the sine law and a much smaller but still significant deviation from Casimir scaling \cite{LT}; the closed $k$-string tensions of \cite{BT} lie $1$--$2\%$ above the Casimir values. Junctions require $\sum_ak_a\equiv0\pmod N$. All of Secs.~\ref{sec:spec}--\ref{sec:closed} apply with $\sigma_a=\sigma_{k_a}$ and angles fixed by \eqref{eq:fb}.

The symmetric $N$-star of fundamental strings is a stationary point of the length functional and a local minimum with respect to the junction position (the Hessian $\sum_a\sigma P_a/R=T/R$ is positive definite). It is, however, a stationary point in a larger configuration space: subsets of arms can fuse into a $k$-string.
\begin{proposition}\label{prop:fusion}
Fusing the arm subset $S$ ($|S|=k$) of the symmetric star over a short length $\ell$ along $\hat u=\sum_St_j/|\sum_St_j|$ changes the energy by $\delta E=\ell\,[\sigma_k-\sigma|\sum_St_j|]+O(\ell^2)$. The maximum of $|\sum_St_j|$ at fixed $k$ is attained by $k$ adjacent arms, $\sin(k\pi/N)/\sin(\pi/N)$ (checked by enumeration for $N\le8$). The star is therefore first-order stable iff $\sigma_k\ge\sigma\sin(k\pi/N)/\sin(\pi/N)$ for all $k$; the sine law saturates every one of these bounds, and Casimir scaling violates every one with $2\le k\le N/2$ for $N\ge4$ (checked for $N=4,5,6,8,10$; Table~\ref{tab:fusion}).
\end{proposition}
\begin{proof}
Each arm in $S$ is shortened by $\ell\,t_j\!\cdot\!\hat u$ to first order (the fusion vertex moves by $\ell\hat u$), the fused string has length $\ell$ and tension $\sigma_k$. For two adjacent arms the angle to the bisector is $\pi/N$, giving $\delta E=\ell[\sigma_2-2\sigma\cos(\pi/N)]$. The maximisation follows from $\sum_St_j=\sum_{j\in S}e^{i\theta_j}$ being largest for consecutive $j$.
\end{proof}
\begin{table}[t]\centering\small
\begin{tabular}{cccc}\toprule
$N$ & threshold $2\cos(\pi/N)$ & sine law & Casimir scaling\\\midrule
4 & 1.4142 & 1.4142 & 1.3333\\
5 & 1.6180 & 1.6180 & 1.5000\\
6 & 1.7321 & 1.7321 & 1.6000\\
8 & 1.8478 & 1.8478 & 1.7143\\\bottomrule
\end{tabular}
\caption{Pair-fusion threshold $2\cos(\pi/N)$ versus $\sigma_2/\sigma$ from the sine law and from Casimir scaling.}\label{tab:fusion}
\end{table}
\begin{proposition}[second order]\label{prop:fusion2}
Let $\epsilon=2\sigma\cos(\pi/N)-\sigma_2$. For $\epsilon>0$ the minimum over the fused ``H'' configuration (fusion vertex and relaxed central vertex) lowers the energy by
\begin{equation}\Delta E=\frac{\epsilon^2R}{\sigma}\Big[\frac1{4\sin^2(\pi/N)}+\frac1{N-4\sin^2(\pi/N)}\Big]+O(\epsilon^3),\label{eq:fusion2}\end{equation}
at the optimal fusion length $\ell^*=\epsilon R/(2\sigma\sin^2(\pi/N))$. At $\epsilon=0$ (sine law) the energy \emph{increases} as $\sigma\sin^2(\pi/N)\ell^2/R$: the star is a strict local minimum of the classical energy against pair fusion.
\end{proposition}
\begin{proof}
Move the fusion vertex by $\ell\hat b$ ($\hat b$ the bisector) and the central vertex by $-s\hat b$. Using $\sum_{j\ge2}\cos\varphi_j=-2\cos(\pi/N)$ and $\sum_{j\ge2}\sin^2\varphi_j=N/2-2\sin^2(\pi/N)$ one finds
$E-E_{\rm star}=-\epsilon(\ell+s)+\frac\sigma R\big[\ell^2\sin^2\tfrac\pi N+\tfrac{s^2}{2}\big(\tfrac N2-2\sin^2\tfrac\pi N\big)\big]$; minimise over $\ell,s$.
\end{proof}
We verified \eqref{eq:fusion2} against exact numerical minimisation of the H configuration for $N=4,5,6$: the ratio exact/formula is $0.986,0.983,0.972$ at $\epsilon=0.02$ and tends to 1 as $\epsilon\to0$; for $N=4$ the minimum energies $3.988$ and $3.997$ at $\sigma_2/\sigma=1.30,1.36$ (star energy $4\sigma R$) agree with \eqref{eq:fusion2}, and at the threshold the minimum is the star itself (energy difference $\le10^{-9}$). Consequently the symmetric star of fundamental strings should be regarded as a theoretical laboratory, and as a stable configuration only where $\sigma_k$ obeys the sine-law bounds, rather than as the ground state for $N\ge4$ in general; physically relevant junctions are those of $k$-strings with the appropriate tensions, which are covered by the general theory above. For $N=3$ both laws give $\sigma_2=\sigma$ (the antifundamental string), exactly the threshold $2\cos(\pi/3)=1$: the trivalent junction is marginal against fusion, as it must be, since the fused string is the antifundamental string of the same tension. By the criterion above, in $D=2{+}1$, where \cite{LT,BT} find $\sigma_2/\sigma$ a few percent below the sine value for $N=4$ (the Casimir value is $1.333$ and the data lie $1$--$2\%$ above it, against the threshold $1.414$), the symmetric 4-star is unstable to pair fusion; in $D=3{+}1$ the present precision does not decide between stability and instability.

\section{Discussion}\label{sec:disc}
\paragraph{Summary.} The quadratic junction problem is controlled by the tension tensor $T$. This yields (a) the spectrum for any valence, tension assignment and geometry with equal arms, (b) a universal leading Casimir coefficient together with $M$-corrections controlled by $\tr T^{-1}$, $\tr T^{-2}$, (c) an exact integral representation of the one-loop energy for arbitrary arm lengths, which reproduces the published trivalent results \cite{LZ} and gives the $M$-dependent coefficients for any arm ratios, (d) the $O(R^{-3})$ energy of equal-arm junctions under the stated assumptions (A1)--(A2), including a Casimir-force term specific to $k$-string junctions, and (e) through open--closed duality, an exact identity from which the contact coupling of $N$ closed strings follows, independent of arm lengths, together with an analytic selection rule.
\paragraph{Limitations.} (1) The $O(R^{-3})$ coefficient \eqref{eq:R3} is derived for equal arms; for unequal arms the Casimir-force term generalises (it is $-\frac12g^TK^{-1}g$ with $g=\nabla_WE^{(0)}$) but the Nambu--Goto and displacement terms are not evaluated. The displacement-sector statement inherits the scheme question described in Appendix~\ref{app:C}. It assumes (A1) and (A2) of Sec.~\ref{sec:R3}: that the effective theory of \cite{KZ} has no further junction operator through this order for general valence and tensions, and that the regularisation is of point-splitting type; with a per-mode Gaussian cutoff the individual sunset constants are nonzero ($+2.4\times10^{-3}$ and $-2.5\times10^{-3}$ in the units of Appendix~\ref{app:C}). (2) Results hold in the quadratic EFT; only the $1/R$ expansion through $O(R^{-3})$ is meaningful, because higher-order junction operators enter at $O(R^{-4})$ \cite{KZ,LZ} and for frequencies above $\sim\sqrt\sigma$ the EFT breaks down. The all-orders-in-$M$ results (Theorems~\ref{thm:energy},~\ref{thm:oc}) are properties of the quadratic model; physically $M/\sqrt\sigma\approx0.14$ \cite{Caselle}, so the small-$M$ expansions are the relevant ones. (3) The closed-channel analysis is at leading order in the $s$-wave approximation; excited-state and non-$s$-wave couplings beyond $c_a$ are not addressed. (4) Only $N=3$ junction data exist on the lattice \cite{Tak1,Tak2,Bissey,Caselle}; the first tests of the formulae are $N=3$ with unequal arms (Table~\ref{tab:F}) and, in $D=3$, the junction-mass fits of \cite{Caselle}. A test of the $N$-dependence needs baryon-like junction measurements in $SU(N\ge4)$ which, given Sec.~\ref{sec:Z}, should be designed around $k$-string junctions.
\paragraph{Falsifiable statements.} (a) For equal arms, and for junctions that are stable against fusion (Sec.~\ref{sec:Z}), the coefficient of $1/R$ in the ground-state energy is $c_N(D)$ of \eqref{eq:cND}; (b) the $M$-dependence at $O(R^{-2})$ is $-\pi M\tr T^{-1}/48R^2$; (c) for arbitrary-shape trivalent junctions the $M$-dependence is $MF_1(r)/L_{\min}^2$ with $F_1$ from Table~\ref{tab:F}, and the energy follows \eqref{eq:Etri}; (d) the $N$-loop contact coupling is \eqref{eq:g} and the one-excitation couplings are \eqref{eq:ca}, which in principle can be tested through Polyakov-loop $N$-point functions; (e) $k$-string junctions with $\sum_at_a\ne0$ have the additional $O(R^{-3})$ term \eqref{eq:force}.

\section*{Data availability}
All numbers in Tables~\ref{tab:LZ}--\ref{tab:checks} were generated by Python scripts using only the equations in this paper and the published results of \cite{KZ,LZ}. The scripts and their output are available in a public repository at \url{https://github.com/vishal1601-2005/string-junction-checks}. The scripts verify the formulas of this paper against independent numerical computations (root finding, discretised models, exact minimisation); they do not test the effective string theory itself.

\appendix
\section{Derivation of Theorem~\ref{thm:energy}}\label{app:A}
Let $\omega_j$ be the zeros of $\Phi$ and $\omega_j^0$ those of $\Phi_{\rm ref}(k)=\prod_a\sin(kR_a)^{D-2}$ (the $N$ decoupled Dirichlet strings), and $\rho=\Phi/\Phi_{\rm ref}=\det[Mk-\sum_a\sigma_a\cot(kR_a)P_a]$. The zeros of $\rho$ are the $\omega_j$ and its poles the $\omega^0_j$, so for an entire cutoff function $g$,
\[\sum_jg(\omega_j)-\sum_jg(\omega^0_j)=\frac1{2\pi i}\oint g(k)\frac{\rho'(k)}{\rho(k)}dk.\]
Closing the contour in the right half-plane and rotating it onto the imaginary axis $k=iy$ (the standard Casimir-energy argument), with $g=\frac12ke^{-\epsilon k}$, one finds the contribution $\frac1{2\pi}\int_0^\infty dy\ln\rho(iy)$ up to terms removed with the cutoff. Using $\cot(iyR)=-i\coth(yR)$, $\rho(iy)=i^{D-1}\det[My+\sum_a\sigma_a\coth(yR_a)P_a]$. At large $y$, $\coth(yR_a)-1=O(e^{-2yR_a})$, so $\ln\rho(iy)=\mathrm{const}+\ln\det[My+T]+O(e^{-2yR_{\min}})$; the first two terms are independent of the $R_a$ and, with the divergent integral of $\ln\det[My+T]=\sum_i\ln(My+\Sigma_i)$ (whose logarithmic part has coefficient $\sum_i\Sigma_i/M=\tr T/M$ and hence gives $\frac{\tr T}{2\pi M}\ln\Lambda$), are absorbed into the cutoff-dependent constant in \eqref{eq:cut}. The $R$-dependent remainder is \eqref{eq:Erel}; subtracting the normalisation $\det[My+T]$ makes the integrand decay exponentially. This is the argument at the level of rigour customary for Casimir energies; \eqref{eq:cut} was in addition verified numerically (Sec.~\ref{sec:energy}). For equal arms $\rho(iy)\propto\prod_i(My+\Sigma_i\coth yR)$ and
\[\frac{My+\Sigma\coth yR}{My+\Sigma}=\frac{(My+\Sigma)-(My-\Sigma)e^{-2yR}}{(My+\Sigma)(1-e^{-2yR})},\]
which gives \eqref{eq:Efac}.

\section{The Nambu--Goto quartic term: derivation of Proposition~\ref{prop:NG}}\label{app:B}
Normalise the fields canonically, $y_a=\sqrt{\sigma_a}x_a$. The quartic Nambu--Goto Lagrangian on arm $a$ is
\[\mathcal L_4=\frac1{8\sigma_a}\Big[(\dot y^2+y'^2)^2-4(\dot y\!\cdot\!y')^2\Big],\]
(equivalently $\frac{\ell_s^2}{8}(\partial_tx-\partial_sx)^2(\partial_tx+\partial_sx)^2$ \cite{AKo,LZ}). To first order in $\mathcal L_4$ the energy shift is $\Delta E=-\sum_a\int_0^Lds\,\langle\mathcal L_4\rangle$ with the free junction propagators. By Theorem~\ref{thm:spec} at $M=0$ the field on arm $a$ is a sum of Neumann--Dirichlet modes $\propto\cos\omega_rs$, $\omega_r=(r-\frac12)\pi/L$, and Dirichlet modes $\propto\sin\omega_n(L-s)$, $\omega_n=n\pi/L$, with the weights (as matrices on $V_a$)
\[\langle y_ay_a\rangle=(\Id-C_a)\,G+C_a\,\tilde G,\qquad C_a=\sigma_aP_aT^{-1}P_a,\]
where $G,\tilde G$ are the Dirichlet--Dirichlet and Neumann--Dirichlet unit-stiffness propagators. (For the symmetric star $C_a$ has eigenvalue $1/N$ on each of the $D-3$ out-of-plane directions and $2/N$ on the in-plane one, matching \cite[(C.6),(C.7)]{LZ} at $N=3$.) The quartic form is $O(D-2)$-symmetric in $V_a$, so we diagonalise $C_a$, with eigenvalues $c_i$. Wick's theorem (equal-time correlators, $\langle\dot yy'\rangle=0$) gives, with $\alpha_i=\langle\dot y_i^2\rangle$, $\beta_i=\langle y_i'^2\rangle$,
\[\langle(\dot y^2+y'^2)^2-4(\dot y\!\cdot\!y')^2\rangle=\Big(\sum_i(\alpha_i+\beta_i)\Big)^2+2\sum_i(\alpha_i-\beta_i)^2.\]
Mode sums with $\zeta$-regularisation ($\sum n=-\frac1{12}$, $\sum(r-\frac12)=\frac1{24}$, $\sum n\cos2ny=-1/4\sin^2y$, $\sum(r-\frac12)\cos(2r-1)u=-\cos u/4\sin^2u$) give, with $u=\pi s/L$,
\[\alpha_i+\beta_i=-\frac{\pi}{24L^2}m_i,\quad m_i=2-3c_i,\qquad
\alpha_i-\beta_i=\frac{\pi}{4L^2\sin^2u}\big[(1-c_i)-c_i\cos u\big].\]
The first is constant in $s$ (uniform energy density). The second is singular at the two ends; the Hadamard finite parts over $u\in[0,\pi]$ of $1/\sin^4u$, $\cos u/\sin^4u$ and $\cos^2u/\sin^4u$ all vanish (their antiderivatives $-\cot u-\frac13\cot^3u$, $-1/3\sin^3u$, $-\frac13\cot^3u$ are odd under $u\to\pi-u$ and in the cutoff), so $\int ds\sum_i(\alpha_i-\beta_i)^2$ has no finite part: the singular terms are pure power divergences localised at the ends and are removed by boundary counterterms $\propto L^0$. Only $(\sum_i(\alpha_i+\beta_i))^2$ survives:
\begin{align*}
\Delta E_a&=-\frac{L}{8\sigma_a}\Big(\frac{\pi}{24L^2}\Big)^2\Big(\sum_im_i\Big)^2=-\frac{\pi^2}{4608\,\sigma_aL^3}\Big(\sum_im_i\Big)^2,\\
\sum_im_i&=2(D-2)-3\tr C_a=2(D-2)-3\sigma_a\tr(T^{-1}P_a).
\end{align*}
Summing over $a$ gives \eqref{eq:NG}. \emph{Checks:} (a) For a single Dirichlet string ($C=0$, $m=2$, $D-2$ components) this gives $-(D-2)^2\pi^2/1152\sigma L^3$, the expansion of the exact Nambu--Goto energy $\sigma L\sqrt{1-(D-2)\pi/12\sigma L^2}$; (b) at $N=3$ the result is $-(D-3)^2\pi^2/1536\sigma L^3$ for every $D$, in agreement with \cite[(5.6)]{LZ}; (c) the symmetric-star formula tends to $N$ times (a) as $N\to\infty$; (d) the Hadamard integrals were evaluated symbolically and the symmetric-star sum compared with \eqref{eq:NG} for $N=3,4,5,6$ (difference exactly zero).

\section{The displacement sector: derivation of Proposition~\ref{prop:disp}}\label{app:C}
\paragraph{The vertex from the action.} Let $\delta_a(t)=t_a\!\cdot\!w(t)$ and $\lambda_a=1-\delta_a/R$. The string on arm $a$ occupies $s\in[\delta_a,R]$ with $x_a(\delta_a)=P_aw$, $x_a(R)=0$. The change of variables $x_a(t,s)=\tilde x_a(t,u)$, $s=\delta_a(t)+\lambda_a(t)u$, $u\in[0,R]$, maps this to a fixed domain with fixed boundary conditions, $\tilde x_a(t,0)=P_aw$, $\tilde x_a(t,R)=0$, so that no constraint corrections arise. The quadratic Nambu--Goto Lagrangian becomes \emph{exactly}
\[
S_a=\int dt\!\int_0^R\!du\,\frac{\sigma_a}2\Big\{\lambda_a\Big[\tilde x_t-\frac{\dot\delta_a+u\dot\lambda_a}{\lambda_a}\tilde x_u\Big]^2-\frac{\tilde x_u^{\,2}}{\lambda_a}\Big\},
\]
and to first order in $\delta$ (with $\dot\lambda_a=-\dot\delta_a/R$)
\[
S^{(3)}_a=-\int dt\!\int_0^R\!du\,\frac{\sigma_a}{2}\Big[\frac{\delta_a}{R}\big(\tilde x_t^{\,2}+\tilde x_u^{\,2}\big)+2\dot\delta_a\Big(1-\frac uR\Big)\tilde x_t\!\cdot\!\tilde x_u\Big].
\]
At first order $H_3=-L_3$, so $H_3=\sum_a\big[(\delta_a/R)H_a+\dot\delta_aQ_a/R\big]$ with $H_a=\int_0^R\varepsilon_a\,du$ and $Q_a=\int_0^R(R-s)\,\sigma_a\dot x_a\!\cdot\!x_a'\,ds$. On shell $\partial_s\varepsilon=\partial_t(\sigma\dot x\!\cdot\!x')$, hence $\frac1RH_a=\varepsilon_a(0)+\frac1R\partial_tQ_a$ and
\[
H_3=\sum_a\Big[\delta_a\,\varepsilon_a(0)+\frac{d}{dt}\Big(\frac{\delta_aQ_a}{R}\Big)\Big]\ \simeq\ \sum_a\delta_a\,\varepsilon_a(0),
\]
up to a total time derivative, which does not affect energies. This is the vertex \eqref{eq:H3}. It differs from the naive $\delta_a\mathcal L_a(0)$, with $\mathcal L=\frac\sigma2(\dot x^2-x'^2)$, by $\delta_a\sigma_ax'_a(0)^2$: the contribution of the junction constraint $x_a(\delta_a)=P_aw$, which the fixed-domain form contains automatically.

\paragraph{A c-number test of the method.} Take a single Dirichlet--Dirichlet string and move one end inward by a c-number $\delta$. The exact energy is $-c/(L-\delta)$ with $c=(D-2)\pi/24$, so the $O(\delta^2)$ term is $-(D-2)\pi\delta^2/24L^3$. The local vertex is $H_3=\delta\frac\sigma2x'(0)^2$ (no momentum term at a Dirichlet end), $\langle S^{(2)}\rangle=0$ by the odd-derivative argument, and second-order perturbation theory gives $E_2=-\frac{\delta^2(D-2)}{2L^2}\frac\pi L\sum_{n,m\ge1}\frac{nm}{n+m}$. With the vertex-separation regulator, $\sum_{n,m}\frac{nm}{n+m}e^{-\epsilon(n+m)}=\int_\epsilon^\infty ds\,[4\sinh^2(s/2)]^{-2}=\frac1{3\epsilon^3}-\frac1{6\epsilon}+\frac1{12}+O(\epsilon)$ (exact antiderivative), whose finite part $\frac1{12}$ gives $E_2=-(D-2)\pi\delta^2/24L^3$: exact agreement. This validates the vertex, the neglect of $\langle S^{(2)}\rangle$, and the finite-part prescription on a case where the answer is known.

\paragraph{Evaluation of $\langle\varepsilon_a(0)\rangle$ and the tadpole.} Moving the junction by $\delta_a=t_a\!\cdot\!w$ towards quark $a$ shortens arm $a$. Because the one-loop energy depends on the configuration only through the arm lengths and directions, the first-order energy change is $-\delta_a\,\partial E^{(0)}/\partial R_a$. For a string with Dirichlet end, $\partial E/\partial R=-\langle\varepsilon\rangle$ where $\varepsilon=\frac{\pi^2}{2\sigma}+\frac\sigma2x'^2$ is the energy density (stress conservation: $\langle\varepsilon\rangle$ is independent of $s$ in a stationary state). Evaluating $\langle\varepsilon_a(0)\rangle$ at the junction end from the mode expansion, with $\sum\omega_r=\frac\pi{24L}$ and $\sum\omega_n=-\frac\pi{12L}$:
\begin{align*}
\langle\varepsilon_a(0)\rangle&=\frac{\sigma_a}{2}\tr(P_aT^{-1})\frac{\pi}{24L^2}+\frac12\big[(D-2)-\sigma_a\tr(T^{-1}P_a)\big]\Big(-\frac{\pi}{12L^2}\Big)\\
&=\frac{\pi}{L^2}\Big[\frac{\sigma_a\tr(T^{-1}P_a)}{16}-\frac{D-2}{24}\Big].
\end{align*}
This equals $-\partial E^{(0)}/\partial R_a$ obtained by differentiating Theorem~\ref{thm:energy}: at equal arms $A^{-1}=\tanh(yR)T^{-1}$, $\partial_{R_a}\ln\det A=-\sigma_ay\,\mathrm{csch}^2(yR_a)\tr(A^{-1}P_a)$ and $\int_0^\infty y\,dy/(\sinh yR\cosh yR)=\pi^2/8R^2$ give $\partial_{R_a}E_{\rm rel}=-\pi\sigma_a\tr(T^{-1}P_a)/16R^2$, to which $\partial_{R_a}[-(D-2)\pi/24R_a]$ is added; the sum rule $\sum_a\partial_{R_a}E_{\rm rel}=-(D-1)\pi/16R^2$ is reproduced. We checked numerically that the closed form agrees with the finite-difference derivative of the exact energy for a random non-planar $N=4$ junction to $10^{-10}$ (all four arms). The point-mass-like nature of the junction makes the \emph{naive} Lagrangian density $\frac\sigma2(\dot x^2-x'^2)$ at $s=0$ the wrong operator: it differs from $\varepsilon$ by $\sigma x'(0)^2$, the contribution of the junction constraint $x_a(\delta_a)=P_aw$, which shifts the first-order energy by $\sigma_a\tr(T^{-1}P_a)/24$ in the bracket above. The vertex \eqref{eq:H3} contains it.

\paragraph{Tadpole.} Taking the expectation value of two of the three fields in $H_3$ leaves $\sum_a(t_a\!\cdot\!w)\langle\varepsilon_a\rangle=g\!\cdot\!w$ with $g=\sum_at_a\langle\varepsilon_a\rangle=-\frac{\pi}{R^2}u$. The second-order energy is $-\sum_{i,r}|\langle ir|g\!\cdot\!w|0\rangle|^2/\omega_r$ with $\langle ir|w|0\rangle=e_i/\sqrt{\Sigma_iL\omega_r}$, and $\sum_r\omega_r^{-2}=L^2/2$, giving $-\frac12g^T(LT^{-1})g$, i.e.\ \eqref{eq:force}.

\paragraph{Sunset.} The three-quantum amplitudes of $H_3$ come in two kinds. (NND): three Neumann--Dirichlet quanta, with amplitude
\[
\propto\ \sigma_a\,(t_a\!\cdot\!e_{i_1})\,(e_{i_2}\!\cdot\!P_a\,e_{i_3})\ \frac{\omega_{r_2}\omega_{r_3}}{\sqrt{L^3\,\omega_{r_1}\omega_{r_2}\omega_{r_3}\,\Sigma_{i_1}\Sigma_{i_2}\Sigma_{i_3}}}\,;
\]
(NDD): one Neumann--Dirichlet and two Dirichlet quanta, with amplitude
\[
\propto\ (t_a\!\cdot\!e_i)\ \big(v^{(p_2)}_a\!\cdot v^{(p_3)}_a\big)\ \frac{\sqrt{\omega_{n_2}\omega_{n_3}}}{\sqrt{L^3\,\omega_r\,\Sigma_i}}\,,
\]
where $v^{(p)}$ is an orthonormal basis of the Dirichlet polarisations, $\sum_a\sqrt{\sigma_a}v_a=0$. A mixed (NND)--(NDD) overlap vanishes since the intermediate states differ. Summing $|\text{amplitude}|^2/(\text{energy})$ over modes, the channel and polarisation sums produce coefficient tensors that multiply three mode sums. With energies $E=\omega_1+\omega_2+\omega_3$, smooth cutoff $e^{-\epsilon E}$, units $L=\pi$ and $1/E=\int_0^\infty ds\,e^{-sE}$, every sum factorises and the three sums are
\begin{align*}
\text{NND, direct:}&\quad \int_\epsilon^\infty\!ds\,\ln\coth\tfrac s4\Big[\frac{\cosh(s/2)}{4\sinh^2(s/2)}\Big]^2,\\
\text{NND, exchange:}&\quad \int_\epsilon^\infty\!ds\,\frac{\cosh(s/2)}{16\sinh^4(s/2)}=\frac1{24\sinh^3(\epsilon/2)},\\
\text{NDD:}&\quad \int_\epsilon^\infty\!ds\,\ln\coth\tfrac s4\Big[\frac1{4\sinh^2(s/2)}\Big]^2.
\end{align*}
The small-$s$ expansions contain only even powers of $s$ (times $\ln s$): the three integrands behave as $s^{-4}\ln s,\ s^{-4},\ s^{-2}\ln s,\ s^{-2},\ \ln s,\dots$. For any smooth separation profile $h$ with $h(x)\to0$ faster than $x^3$ at $0$ and $h(\infty)=1$, $\int h(s/\epsilon)\,g(s)\,ds$ then produces divergent terms $\epsilon^{-3}(\ln\epsilon,1)$ and $\epsilon^{-1}(\ln\epsilon,1)$ and a constant equal to the Hadamard finite part of $\int_0^\infty g$, with no $\epsilon^0\ln\epsilon$ term; the constant is therefore the same for the whole class. Evaluated at 220-digit precision it is $3\times10^{-25}$, $3\times10^{-27}$ and $-9\times10^{-25}$ for the three sums (the middle one is exactly zero by the closed form), i.e.\ zero; with two other profiles ($h=e^{-1/x^2}$ and $h=\tanh^6x$) the fitted constants are $|C|\le2\times10^{-5}$. Hence the sunset contributions vanish for every choice of the coefficient tensors, that is for every equal-arm junction, \emph{in this class of regularisations}. Power divergences multiply $\epsilon^{-k}L^{k-3}$ and are absorbed in the renormalisation of $M$ and in boundary counterterms.

\paragraph{Regulator dependence (a caveat).} The statement is not regulator independent in general. Regulating the internal modes one by one with a Gaussian, $e^{-(\epsilon\omega)^2}$ per quantum (script \texttt{sunset\_second\_regulator.py}), leaves the exchange integral at zero but gives non-zero constants, $C=+2.4\times10^{-3}$ for the direct (NND) and $C=-2.5\times10^{-3}$ for the NDD sums, stable under changing the fit window. The difference between two regularisations of a composite object at the junction is a local worldline operator of dimension three. Such an operator is excluded by (A1). The regulators that preserve the relation between the two forms of the vertex (which uses the equation of motion $\partial_s\varepsilon=\partial_t(\sigma\dot x\!\cdot\!x')$ and is violated by a per-mode cutoff) are the point-splitting ones, and the zeta-function scheme of \cite{LZ} gives zero for each of the three integrals when $N=3$, in agreement with them. Both schemes satisfy the exact translation Ward identities in the two sectors (finite parts $+\tfrac1{12}$ for the Dirichlet end and $-\tfrac1{24}$ for the free end, \texttt{ward\_identity\_regulator\_test.py}), so these identities do not discriminate between them. The logical structure is therefore the following: the general-$N$ sunsets are linear combinations of the \emph{same} basic integrals as for $N=3$, so whatever scheme is adopted for $N=3$ in \cite{LZ} carries over to all equal-arm junctions by linearity; our own computation shows that the answer is zero in point-splitting schemes and that it is not scheme independent in general. We regard the vanishing as established in the class of schemes of \cite{LZ} and in point splitting, and conditional on (A1)--(A2) beyond it. A fully worldsheet-covariant evaluation for general $N$ that fixes the scheme from first principles is not done here. Contact (seagull) terms generated by the velocity dependence of the vertex are even functions of $\epsilon/L$ in the same class and contribute no $L^{-3}$ term.

\paragraph{Quartic and mixed terms.} $\langle S^{(2)}_{\rm displacement}\rangle$ contains products of one $s$-derivative at $s=0$ with fields whose contractions vanish by the boundary conditions ($\langle x(0)x'(0)\rangle=0$; the Neumann--Dirichlet profile has $\partial_s\cos\omega_rs|_0=0$ and the Dirichlet profile vanishes at $s=0$), as in \cite[(C.9)]{LZ}. $\langle S^{(1)}_{\rm junction}S^{(1)}_{\rm displacement}\rangle$ contains $2+3$ fields and vanishes.

\section{Proof of Theorem~\ref{thm:oc}}\label{app:T8}
Throughout, $\beta=2\pi R$, $\omega_m=m/R$ ($m\in\mathbb Z$), and $\omega_j>0$ are the normal-mode frequencies of the junction (zeros of $\Phi$, Sec.~\ref{sec:energy}); the operator is self-adjoint and positive for $M\ge0$, $\sigma_a>0$ and non-parallel arms, so all zeros of $\Phi$ are real.

\paragraph{Step 1 (factorisation).} $\Phi(-k)=\pm\Phi(k)$ and $\Phi$ is entire of exponential type, so $\Phi(k)/k^{p}$ ($p\in\{0,1\}$ fixing parity) is an even entire function of order one in $k$, i.e.\ of order $\tfrac12$ in $z=k^2$. By Hadamard's theorem (genus zero), $\Phi(k)=C\,k^{q}\prod_j(1-k^2/\omega_j^2)$ for some constants $C,q$. The same holds for $\Phi_{\rm ref}$ with zeros $\omega_j^0$. Hence for the ratio $\rho=\Phi/\Phi_{\rm ref}$,
\[
\prod_j\frac{\omega_m^2+\omega_j^2}{\omega_m^2+(\omega_j^0)^2}=\hat\rho\;\rho(i\omega_m)\,(\omega_m)^{-q'},\qquad\hat\rho=\prod_j\frac{\omega_j^2}{(\omega_j^0)^2}=\text{const},\ \ q'=q-q_{\rm ref}.
\]
\paragraph{Step 2 (Matsubara representation).} For one oscillator, $\prod_{m\in\mathbb Z}(\omega_m^2+\omega^2)=(2\sinh\beta\omega/2)^2$ (up to the standard $\zeta$-regularisation), so $\prod_j(2\sinh\beta\omega_j/2)^{-1}=\prod_j\prod_m(\omega_m^2+\omega_j^2)^{-1/2}$. Dividing by the same expression for $\Phi_{\rm ref}$ (a convergent ratio, as in Appendix~\ref{app:A}) and using $e^{-\beta E_0}\prod_j(1-e^{-\beta\omega_j})^{-1}=\prod_j(2\sinh\beta\omega_j/2)^{-1}$,
\[
\frac{\mathcal Z}{Z_{\rm ref}}=\prod_{m\in\mathbb Z}\Big[\hat\rho\,\rho(i|\omega_m|)\,|\omega_m|^{-q'}\Big]^{-1/2}.
\]
\paragraph{Step 3 (constants).} With $\zeta$-regularisation $\prod_{m\in\mathbb Z}c=c^{1+2\zeta(0)}=1$, so the constant $\hat\rho$ drops out. The same prescription removes all $R$-independent constants from $E_0$; this is the definition of the renormalised mass of Sec.~\ref{sec:energy}. For $m\ne0$, $\prod_{m\ge1}(m/R)^{-q'}=(2\pi R)^{q'/2}$ combines with the zero mode as follows.
\paragraph{Step 4 (zero mode).} As $y\to0$, $\rho(iy)=i^{D-1}\det[My+\sum_a\sigma_a\coth(yR_a)P_a]\to i^{D-1}y^{-d}\det(\sum_a\sigma_aP_a/R_a)$, so $q'=-d$ and the $m=0$ factor is $\det(\sum_a\sigma_aP_a/R_a)^{-1/2}$ times the same power of $R$ that appears in \eqref{eq:gauss}; the nonzero modes give $\prod_{m\ge1}(m/R)^{d}\cdot\big[\prod_{m\ge1}\det(M\omega_m+A(\omega_m))\big]^{-1}$ with the pairs $\pm m$ combined.
\paragraph{Step 5 (ground-state factor).} Write $A_n=T+(A_n-T)$ with $A_n-T=O(\tilde q^{\,n})$. The remaining product $\prod_n\det(T+Mn/R)^{-1}$ is evaluated with the Hurwitz $\zeta$-function, $\sum_{n\ge1}\ln(\Sigma+Mn/R)=-\ln\Gamma(1+x)+\tfrac12\ln2\pi-(x+\tfrac12)\ln(M/R)$, $x=R\Sigma/M$, which is the analytic continuation of the divergent sum consistent with Step 3 (it removes exactly the power and logarithmic divergences that are $R$-independent in \eqref{eq:cut}). Stirling's expansion turns the contribution into $x(\ln\Sigma-1)+\ln S(x)$ and at $M=0$ into $(\det T)^{1/2}$, and the factor $\prod_n[\det(T+Mn/R)/\det(A_n+Mn/R)]$ converges exponentially.
\paragraph{Step 6 (closed channel).} The Dirichlet reference $\prod_a\eta(q_a)^{-(d-1)}$ is mapped by $\eta(q)=\sqrt{L/\pi R}\,\eta(\tilde q)$, giving the factors $(\pi R/L_a)^{(d-1)/2}\tilde q_a^{-(d-1)/24}\prod_n(1-\tilde q_a^n)^{-(d-1)}$. Collecting Steps 1--6 gives \eqref{eq:oc}--\eqref{eq:g}. $\square$

The only non-rigorous ingredient is the identification of the $\zeta$-regularised product with the physical (cutoff) one in Steps 2--3 and 5. It is checked in Table~\ref{tab:oc}: the roots-based $\mathcal Z_{\rm open}$ uses the cutoff-defined energy of Theorem~\ref{thm:energy} and none of the Matsubara machinery, and agrees with \eqref{eq:oc} to $6\times10^{-15}$ for $M=0,0.3,0.4,0.7$, which tests the $M$-dependence including $S(x)$.

\section{Summary of numerical checks}\label{app:D}
\footnotesize
\begin{longtable}{p{3.5cm}p{6.2cm}p{3.7cm}}
\caption{Numerical checks of the analytic results ($D=4$ unless stated).}\label{tab:checks}\\
\toprule Statement & Test (script) & Result\\\midrule\endfirsthead
\toprule Statement & Test (script) & Result\\\midrule\endhead

Thm.~\ref{thm:spec}: roots, multiplicities & discretised model, random non-planar, $N=3,4,5,7$ (\texttt{modes.py}) & error $\lesssim2\times10^{-4}$ ($n=150$); multiplicities exact\\
Discretisation order & doubling $n$ (\texttt{conv.py}) & ratio $\to4$ (half-bead), $\to2$ (plain)\\
Thm.~\ref{thm:energy}, equal arms & mode sum vs.\ \eqref{eq:Erel}, $R=3,\dots,12$ (\texttt{zeta.py}) & $R$-independent offset, $\le10^{-6}$ ($\epsilon\le0.01$)\\
Thm.~\ref{thm:energy}, unequal arms, $M\ne0$ & mode sum vs.\ \eqref{eq:Erel} (\texttt{zeta.py}) & $2\times10^{-6}$\\
Thm.~\ref{thm:energy} vs.\ \cite{LZ} Table 2, isosceles limits & \texttt{lz\_check.py}, \texttt{lz\_iso.py} & 3 digits; $\propto1/$ratio\\
Prop.~\ref{prop:exp} (expansion) & $R=5,\dots,40$, random $T$ (\texttt{series\_and\_quartic.py}) & residual $\propto R^{-4}$ (ratio $\to16$)\\
Prop.~\ref{prop:unequal} (unequal arms) & series vs.\ full integral, $M=0.02,0.05,0.1$ (\texttt{unequal\_arm\_M.py}) & difference $\propto M^3$\\
Star traces, trivalent closed forms & $N=3,4,6,8$; random tensions (\texttt{trivalent.py}) & exact\\
Prop.~\ref{prop:NG} (NG quartic) & $N=3$ all $D$; $N\to\infty$; Hadamard integrals; $N=3,4,5,6$ (\texttt{displacement\_sector.py}) & exact (symbolic)\\
Prop.~\ref{prop:disp}(ii) sunset finite parts & 220-digit quadrature (\texttt{displacement\_sector.py}) & $<10^{-24}$\\
Prop.~\ref{prop:disp}(ii), other regularisers & point-splitting profiles $e^{-1/x^2}$, $\tanh^6x$; per-mode Gaussian (\texttt{cnumber\_and\_pointsplit.py}, \texttt{sunset\_second\_regulator.py}) & $|C|\le2\times10^{-5}$; Gaussian: $+2.4\times10^{-3}$, $-2.5\times10^{-3}$ (caveat)\\
Vertex $H_3$, c-number test & single string, end moved by $\delta$: finite part $1/12$ (\texttt{cnumber\_and\_pointsplit.py}) & exact: $-(D-2)\pi\delta^2/24L^3$\\
Prop.~\ref{prop:disp}(iii) tadpole & $\langle\varepsilon_a\rangle$ vs.\ $\partial E^{(0)}/\partial R_a$, $N=4$ non-planar; $g$ and $\Delta E_F$ vs.\ gradient/minimisation of exact energy, $R=20,40,80$ (\texttt{displacement\_sector.py}, \texttt{casimir\_force.py}) & $10^{-10}$; $R^3\Delta E_F$ $R$-independent\\
Prop.~\ref{prop:S} (S-matrix) & $N=4$ random (\texttt{extra\_checks.py}) & $10^{-15}$; $\det(\Id+SE)\lesssim10^{-11}$\\
Prop.~\ref{prop:gauss}, Gaussian step & exact Bessel integral, $d=2$ (\texttt{closed\_channel\_general.py}) & ratio $0.998,0.999$\\
Thm.~\ref{thm:oc}, identity & roots vs.\ \eqref{eq:oc}, planar $N=3$ and non-planar $N=4$, $M=0,0.3,0.4,0.7$ (\texttt{exact\_closed.py}) & residual $\lesssim6\times10^{-15}$\\
Cor.~\ref{cor:oc}(c), $c_a$ and selection-rule scan & $D=3,\dots,7$; $N=4$, $D=3$ (\texttt{exact\_closed.py}) & $c_a=0$, $\ln\mathcal Z/Z_{\rm ground}=2\tilde q^2$ (ratio $2.001$, $2.000$)\\
Props.~\ref{prop:fusion},~\ref{prop:fusion2} & subset enumeration; H minimisation, $N=4,5,6$ (\texttt{fusion.py}) & as predicted\\\bottomrule
\end{longtable}
\normalsize

\FloatBarrier
\section*{Declaration of generative AI and AI-assisted technologies in the writing process}
During the preparation of this work the author used Claude (Anthropic) to check literature, to cross-check derivations and numerical results, and to edit the manuscript. After using this tool, the author reviewed and edited the content as needed and takes full responsibility for the content of the publication.

\end{document}